# Ferroelectric hysteresis measurements: the good, the bad, the ugly

Donald M. Evans,[1,2] Julian B. Walker,[3] Philipp Fahler-Münzer,[1] Raymond G. P. McQuaid,[4] J. Marty Gregg,[4] Marin Alexe[1]

[1] Department of Physics, University of Warwick, Coventry CV4 7AL, United Kingdom

[2] Department of Sustainable Energy Technology, SINTEF Industry, Oslo NO-0314, Norway

[3] Department of Materials Science and Engineering, Norwegian University of Science and Technology (NTNU), Trondheim 7036, Norway.

[4] Centre for Quantum Materials and Technologies, Queen’s University Belfast, Belfast BT7 1NN, United Kingdom

* Corresponding authors: donald.evans@sintef.no and r.mcquaid@qub.ac.uk

## Abstract

Ferroelectric materials have been studied for over a century and now form the active elements in a broad range of sensors, actuators and electronic devices. A large and vibrant community continues to explore ferroelectricity in new materials and for new applications, and this depends on identifying ferroelectricity correctly. The most common test is to measure polarization as a function of electric field, the $P(E)$ loop. However, many common physical effects can mimic a ferroelectric loop, and misidentification remains a frequent problem. This work provides an accessible introduction to interpreting $P(E)$ loops correctly. We first show how the key features of a loop follow directly from Landau–Ginzburg theory, as an experimental picture of the double-well energy landscape. We then explain how leaky dielectrics, electrets and measurement artifacts can produce loops with hysteresis and an apparent remanent polarization, and ways they can be distinguished. In particular, we highlight the self-limiting switching step, the corresponding switching-current peaks, and the frequency dependence. We illustrate these ideas with measurements on real ferroelectrics and on clear non-ferroelectrics, including a banana skin and a simple electrical circuit, and conclude with a practical checklist for measuring and interpreting $P(E)$ loops.

# 1. Introduction

Ferroelectricity was discovered over a century ago, and ferroelectric materials have been studied intensively since the 1940s. They now play a central role in technologies such as ultrasound transducers, capacitors, sonar systems and frequency filters.[1–9] Beyond the search for lead-free replacements in existing applications, recent interest has turned to new classes of ferroelectrics and new potential applications, such as negative capacitance, domain-wall electronics, neuromorphic computing, and even dark-matter detection and bone regeneration.[10–20] Materials such as doped hafnia, wurtzite-derived ferroelectrics, polar metals and molecular systems have broadened the field, driving efforts to discover and characterize new ferroelectric phases.[21–28]

Across all of these, correctly identifying ferroelectricity remains a persistent challenge. Crystallography can establish that a structure is polar, but a polar material is by itself only a pyroelectric[3,29] (where a change in the spontaneous polarization occurs in response to a change in temperature). For a material to be ferroelectric, this polar moment must be switchable by an applied electric field, leaving a remanent polarization. Tourmaline is a classic example of a polar crystal that cannot be switched, and is therefore pyroelectric but not ferroelectric.[1,30–32] Wurtzite AlN was likewise considered non-switchable until Sc substitution enabled the demonstration of switching.[33] The criteria are discussed in Section 2.

A common way to test for ferroelectricity is to measure polarization as a function of electric field, $P(E)$. The interpretation can be complicated because similar loop shapes can arise from entirely different physical origins, such as electrets, lossy (particularly non-linear lossy) dielectrics, and even the measurement circuit itself.[34–37] This is especially true for real ferroelectric materials, which often contain mobile charge carriers.

This work aims to provide a conceptual grounding and a practical framework for interpreting $P(E)$ measurements, with a focus on distinguishing true ferroelectric behavior from common artifacts. We first show how the shape of a $P(E)$ loop follows from the phenomenological Landau–Ginzburg theory of phase transitions. We then examine how other mechanisms, such as leakage conduction and electret-like charge trapping, can mimic features of ferroelectric loops. Finally, we discuss how measurement technique and conditions affect the observed loop. We highlight the value of measuring switching currents, varying the measurement frequency, and using pulse protocols such as positive-up-negative-down (PUND) to help separate ferroelectric contributions.

A key point emphasized throughout is that hysteresis and an apparent remanent polarization, while necessary, are not sufficient to confirm ferroelectricity. A more discriminating feature is the *switching step*, which occurs near the coercive field, $E_C$: the field needed to take the material from its remanent polarization, $P_R$, to zero net polarization.[38]

At this field, the polarization changes steeply, then levels off once the switchable volume is exhausted. In current measurements, this step appears as a peak at $\pm E_C$ rather than at the maximum field. The step reflects the bistability captured by the Landau–Ginzburg double-well potential (Section 2.2), and it is absent from the smooth, continuously varying responses of electrets and leaky dielectrics. The switching step is often subtle and does not by itself establish ferroelectricity, but it helps to distinguish ferroelectrics from electrets and other spurious effects.

This work is intended as an introduction and practical guide for students and early-career researchers encountering ferroelectric characterization. The underlying concepts are well documented in seminal textbooks such as Lines and Glass, Wadhawan, and Tagantsev *et al.*[1–3] Definitions of the key terms, with relevant background, are given in IEEE Std 180.[38] However, the frequent misidentification of ferroelectricity in the literature suggests that an explicit, practical guide to interpreting $P(E)$ loops is still needed.[29,34]

## 2. A conceptual framework for ferroelectricity

### 2.1 Definition of a ferroelectric

To paraphrase the definition of Lines and Glass:[1]

*A crystal is ferroelectric if it has two or more orientation states of its spontaneous polarization in the absence of an electric field, and an applied electric field can switch it from one state to another. The states are structurally identical (or mirror images) and differ only in the direction of polarization. Each polar state must be stable in zero field.*

Two ingredients are therefore needed. First, the crystal must be *polar*, meaning it has a spontaneous polarization even without an applied field. This restricts ferroelectrics to the 10 polar point groups, a subset of the 21 non-centrosymmetric groups. Lacking an inversion center is therefore a necessary but not sufficient condition: quartz, for example, is non-centrosymmetric and piezoelectric, but not polar.[39–41] Second, the polarization must be switchable by an electric field. A polar crystal whose polarization cannot be reversed is pyroelectric, but not ferroelectric. Polar symmetry alone therefore never establishes ferroelectricity; switching must be demonstrated experimentally. Polar symmetry is introduced in Supplementary Note 1, and domains in Section 3.1.2.

Ferroelectricity typically arises through a symmetry-lowering phase transition from a higher-symmetry, usually non-polar, phase at the Curie temperature, $T_C$. Lines and Glass call the highest-symmetry phase from which the ferroelectric structure can be described by small distortions the *prototype* phase. For most ferroelectrics this is the high-temperature phase, though in some cases the crystal melts before the prototype phase is reached. The symmetry elements lost at the transition determine how many polarization directions, or domain states, are possible.[1–3,42] For example, the transition of $BaTiO_3$ from cubic ($m\bar{3}m$) to tetragonal ($4mm$) allows six polarization directions, along $\pm x$, $\pm y$ and $\pm z$.[1,43] This link between ferroelectricity and a structural phase transition is explained phenomenologically by Landau–Ginzburg theory, which treats the polarization as an order parameter that becomes non-zero when the prototype phase becomes unstable (Section 2.2).

Ferroelectrics are one member of the broader family of *ferroics*, which also includes ferromagnets and ferroelastics. Each has two or more orientation states that can be switched by the appropriate conjugate field: electric field for polarization, magnetic field for magnetization, and stress for spontaneous strain.[11,42,44–47]

## 2.2 Phenomenological theory of ferroelectrics

### 2.2.1 A simplified Landau–Ginzburg theory-based interpretation

Landau–Ginzburg theory describes a phase transition through the free energy of the crystal as a function of an *order parameter*, a physical quantity that is zero in the high-symmetry phase and non-zero in the low-symmetry phase.[1,3,38] For a ferroelectric, the order parameter is the polarization, $P$.[38] We write the free energy as that of the non-polar prototype phase, $G_0$, plus an extra term, $\Delta G$, that depends on $P$. Close to the transition $P$ is small, so $\Delta G$ can be expanded as a polynomial:

$$\Delta G = \frac{a}{2}P^2 + \frac{b}{4}P^4 + \frac{c}{6}P^6 + \cdots - E.P \qquad \text{- Eq (1)}$$

Only even powers of $P$ appear because the prototype (high symmetry) phase is typically non-polar, so the potential well must be symmetric around the y-axis. The final term, $-EP$, represents the reduction in energy when the polarization is aligned with an applied field $E$: for a ferroelectric $E$ is sometimes termed the ‘conjugate variable’. Following Devonshire, $a = a_0(T - T_0)$, where $T_0$ is the temperature at which the curvature of the free energy at $P = 0$ changes sign, in other words where $P = 0$ changes from being stable to being unstable.[48] For a second-order transition, $T_0$ equals $T_C$; for a first-order transition, it lies below $T_C$. Above $T_C$, $a = 1/(\varepsilon_0\chi)$, where $\chi$ is the dielectric susceptibility.[1–3] The coefficients $a_0$, $b$ and $c$ are taken as constants.

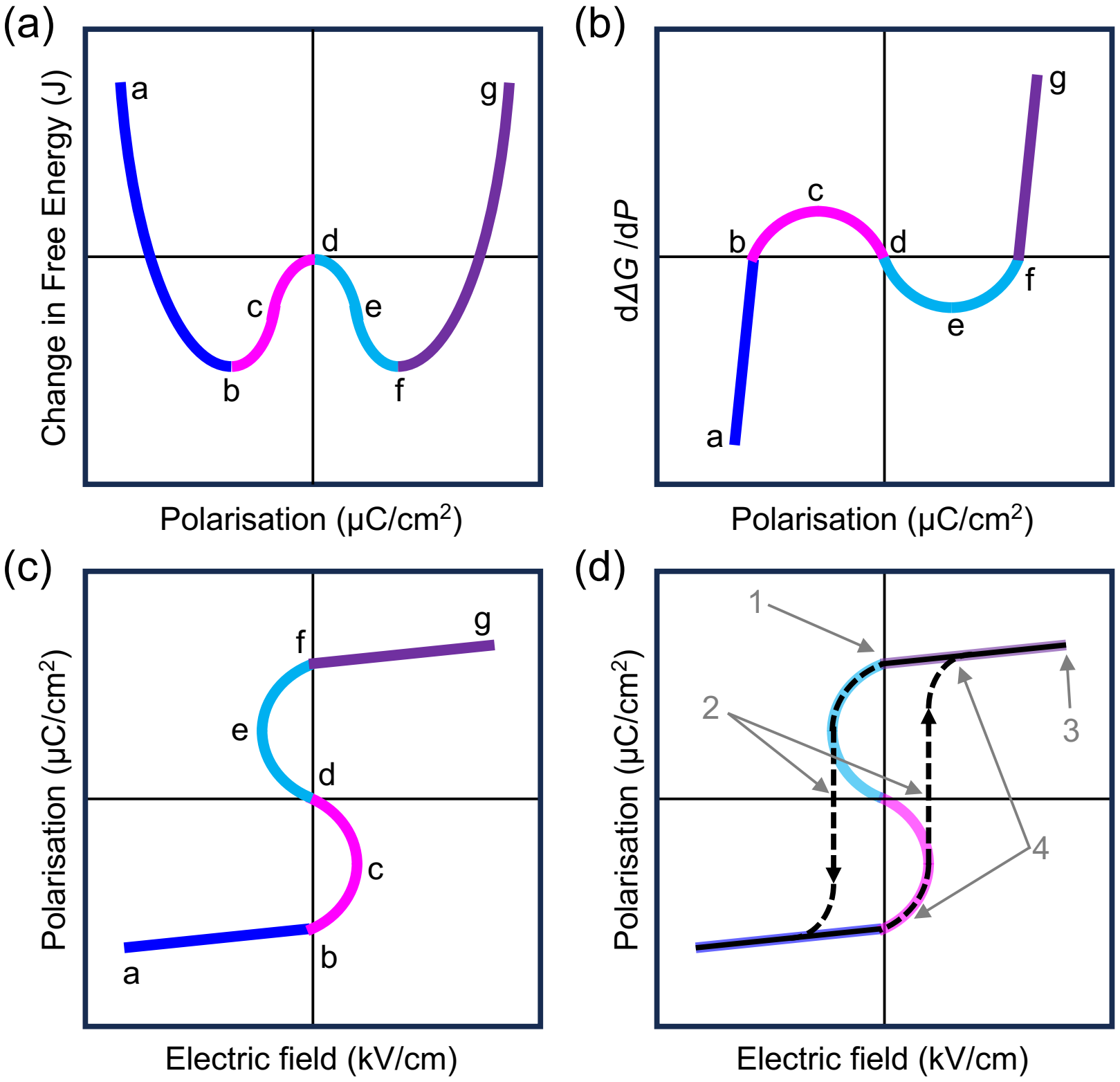

**Figure 1 | P(E) loop from Landau–Ginzburg theory.** (a) Free energy, ΔG, as a function of polarization below the Curie temperature with no applied field (Eq. 1): the double well. (b) The equilibrium states ($d\Delta G/dP = 0$), a graphical representation of Eq (3). (c) The same curve with the axes swapped, so that the field is the independent variable. (d) The resulting hysteresis loop: only the stable parts of (c) are kept, joined by vertical transitions. Letters and colors link features across all panels. Labels in (d): 1, remanent polarization, $P_R$, the polarization remaining at zero field; 2, coercive field, $E_C$, the field at which the polarization reverses; 3, saturation, where switching is complete and the response returns to that of an ordinary dielectric; 4, the switching step, the jump of the polarization from one well to the other.

Figure 1(a) plots Eq. (1) below $T_C$ with $E = 0$. This is the classic double-well potential: two minima at $P = \pm P_S$ (b and f), separated by an energy barrier at $P = 0$ (d). These are the two equivalent polar states required by the definition of a ferroelectric (Section 2.1). In our cartoon picture, the polar states correspond directly to the cation sitting to the left or right of center in Figure S1(b) and (c), and the zero-polarization state, the energy minimum of the high-temperature phase, is now unstable.

To find the minimum energy states, with respect to polarization, we differentiate the change in free energy and set it equal to zero, giving the equation of state:

$$0 = \frac{d\Delta G}{dP} = aP + bP^3 + cP^5 - E \qquad \text{- Eq (2)}$$

This is rearranged to give the electric field as a function of polarization,

$$E = aP + bP^3 + cP^5 \qquad \text{- Eq (3)}$$

Eq. (3), plotted in Figure 1(b), has a simple meaning: it is the field needed to hold the crystal at a given polarization. In experiments we control the field and measure the polarization, so Figure 1(c) swaps the axes. The result is an S-shaped curve with, at small fields, three possible polarizations for each field. Two lie on the outer branches, where polarization increases with field; these correspond to the well minima, and they are locally stable. The third lies on the middle branch, from points c through d to e, which is energetically unstable (i.e. $d^2\Delta G/dP^2 < 0$), and is very rarely observed. Therefore, at points c and e, where the occupied well disappears, the system jumps to the opposite outer branch. Keeping only the stable branches and these jumps gives the hysteresis loop of Figure 1(d).

This is why a $P(E)$ loop is more than a measurement: it offers information about the double-well energy landscape, interpreted in the context of Landau–Ginzburg theory, and each feature of a $P(E)$ loop represents a physical effect. In real ferroelectric materials, these features are linked through domain microstructure (Section 3.1.2).

- **Remanence (1)** exists because some spatial regions of the material remain switched after the field is removed.
- **The coercive field (2)** is the applied field required to drive the net polarisation back from $P = \pm P_R$ to $P = 0$ [38], in the ideal case corresponding to an equal proportion of oppositely polarised domains.
- **Saturation (3)** is reached once the crystal is fully polarised in one direction, and further increases in field lead to ordinary (single-valued) dielectric response.

- **The switching step (4)** is the jump itself: a self-limiting change fundamentally due to unit-cell level dipoles switching into the field-stabilised state (i.e. the energetically favoured potential well minimum).

As discussed in Section 2.3, it is this last feature, rather than hysteresis or remanence alone, that often distinguishes ferroelectric switching from electrets and lossy dielectrics.

One important caveat: real ferroelectrics do not switch this way. Our simplified Landau–Ginzburg theory assumes the whole crystal switches at once, and so predicts coercive fields typically orders of magnitude larger than those measured. In reality, switching proceeds by the nucleation and growth of domains at much lower fields, which also softens the vertical jump into a sloped step (Section 4).[1–3] What survives is the essential physics: two stable states, a switching step between them, and a dielectric response on either side. That is why P(E) loops are an essential starting point for interpreting real ferroelectrics.

### 2.2.2 Assumptions used in the theory

The version of Landau–Ginzburg theory used here is deliberately simplified, to bring out the concepts. Its main assumptions are:

(i) **Proper ferroelectric:** the polarization instability drives the transition, rather than appearing as a by-product of another structural distortion, as in improper ferroelectrics.[2,3,42,49–53]

(ii) **Uniaxial:** the polarization can point along only one axis, so there are just two states, oriented at 180° relative to each other.

(iii) **Polynomial expansion:** the free energy is written as a short power series in P, with only $a$ depending on temperature. Strictly, this is justified only close to the transition, where P is small. Further away, the same form still works well in practice, but the coefficients become temperature-dependent fitting parameters.[54,55] Landau–Ginzburg theory also neglects thermal fluctuations, which dominate very close to $T_C$, although in most ferroelectrics this region is extremely narrow.[56–58]

(iv) **Mechanically free:** all stresses are zero. In real crystals, changing the polarization also changes the lattice strain (Supplementary Note 4), so stress can influence switching.

(v) **Non-polar prototype:** the high-temperature phase is non-polar, so only even powers of $P$ appear in Eq. (1).

(vi) **Homogeneous switching:** the whole crystal switches at once, with no domains or domain walls (Section 3.1.2). This is the main reason the predicted coercive field is far too large (Section 4).

(vii) **Equilibrium:** the polarization responds instantly to the field, so the loop has no time or frequency dependence**,** unlike for real measured loops (Sections 4 and 5).

These assumptions are not essential to Landau–Ginzburg theory, but they reduce it to the simple polynomial of Eq. (1). The approach extends readily, for example to magnetoelectric multiferroics.[59]

## 2.3 What can be confused for a ferroelectric P(E) loop?

Two common impostors can produce $P(E)$ loops with ferroelectric-like features. The first is an **electret**: a material with a long-lived electric polarization that arises not from polar crystal symmetry, but from trapped charge carriers, frozen-in molecular dipoles, or field-induced ionic transport. The second is a **leaky (lossy) dielectric**, which retains no polarization at all: its loop is produced by charges flowing through the sample during the measurement. The two cases are distinguished by the relaxation time of the mobile charge carriers. To add further complication, unoptimized synthesis can leave ferroelectric materials with high concentrations of mobile charge carriers. A real ferroelectric may then show ferroelectric, electret, ionic transport, and leakage contributions together, which makes careful interpretation of $P(E)$ loops critical.

### 2.3.1 What are electrets?

Electrets were originally described by Oliver Heaviside as: *a family of materials that have permanent electrical fields with charges of opposite sign on their extremities*.[60] An excellent introductory description of their properties, including how they can be made from wax, is provided by Gemant[35] and a phenomenological overview is given by Tilley.[36] The term ‘ferroelectret’ is now used in the literature; we advise caution, as it conflates the well-defined origin of ferroelectricity with the original meaning of an electret.[61]

This definition of an electret is clearly very similar to that of a ferroelectric, but the origin of the polarization is entirely different. In a ferroelectric, the polarization comes from the crystal structure: every unit cell carries a dipole moment, and there are two or more symmetry-equivalent polar states to switch between (Section 2.1). In an electret, the polarization comes from charge carriers that have been moved and then trapped, or from molecular dipoles that have been aligned and then frozen in place. This typically happens in response to an applied field; for waxes, the field is applied as they are cooled through their melting temperature.[35] Many electrets can even be re-poled in the opposite direction, but they have no symmetry-equivalent states. One consequence is that electrets can appear “piezoelectric”, in that they deform in response to electric fields, even though they do not meet the symmetry criteria of piezoelectrics.[35,62] The difference lies in where the effect arises. In piezoelectrics and ferroelectrics it arises within each crystalline unit cell, so it has symmetry requirements; in electrets the response is macroscopic, with no such symmetry requirements.

A common mechanism producing a $P(E)$ loop in electrets is the field-induced movement of internal charge carriers, which relax back on timescales longer than the measurement time. Figure 2 shows schematically how this gives a hysteretic $P(E)$ loop. Initially (Figure 2(a)), the carriers are evenly distributed. Applying an electric field separates them (Figure 2(b)), building up a charge imbalance between the two sides of the material (Figure 2(c)). Measuring the surface charge during this process, which is assumed to represent the polarization, gives what is colloquially called a “cigar” or “rugby-ball” shaped $P(E)$ loop (Figure 2(d)). As for the ferroelectric loop in Figure 1(d), the key features of the electret loop are highlighted: (1) remanent polarization and (2) hysteresis. In principle, such loops should saturate once all mobile carriers are separated, but this is rarely seen before the material fails by dielectric breakdown.

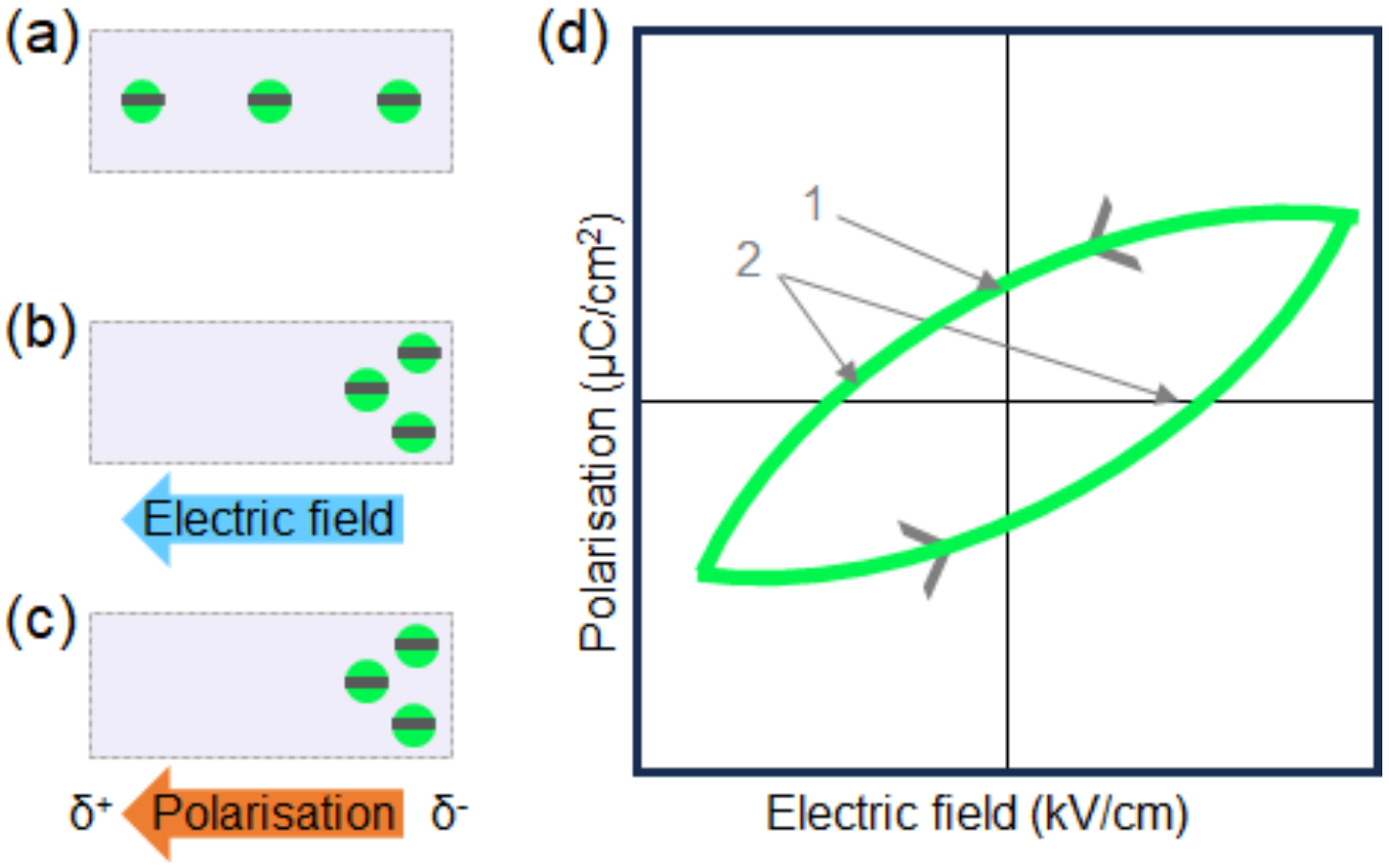

**Figure 2 | Hysteresis loops of an electret**. (a) An n-type electret at equilibrium, e.g. a material with an excess of mobile negative charge carriers. (b) An electric field moves the mobile charge carriers, creating a charge imbalance between the two surfaces. (c) This imbalance creates a build-up of effective positive ($\delta^+$) and negative ($\delta^-$) charge centres. After the field is removed, the

separated charges remain, forming a macroscopic dipole; its dipole moment per unit volume is the measured polarization. (d) The $P(E)$ loop expected for an electret. It shares some critical features with a ferroelectric: (1) a remanent polarization and (2) hysteresis. Critically, there is no switching step, point 4 in Figure 1(d).

Another common impostor stores no polarization at all. In a leaky dielectric, a small current flows through the sample whenever a field is applied. Since P(E) loop reconstruction can involve integrating the total measured current, this unrelated conduction charge is included and inflates the extracted “polarization”. Because the conduction current is largest when the field is largest, charge keeps accumulating while the field is high. The loop therefore opens into the same elliptical shape, with an apparent remanent polarization at zero field.[1] This remanence is not memory: it reflects *when* the current flowed during the cycle, not a polarization stored in the sample. Why this current is mistaken for polarization is explained in Section 3.1. The area of such a loop measures the energy lost to conduction in each cycle. To emphasize how general these loops are, Scott famously showed that one can be measured on a banana skin.[34] In real samples, electret and leakage contributions often coexist and are hard to tell apart by shape alone. Sections 3.5, 4.3 and 5 discuss how to separate them.

### 2.3.2 Distinguishing ferroelectric loops from electrets and leaky dielectrics

As discussed in Section 2.2, the shape of a ferroelectric $P(E)$ loop has a clear theoretical basis (Figure 1). There are four traits that directly link the measurement to the double well potential of ferroelectrics: (1) a remanent polarization, $P_R$; (2) hysteresis; (3) saturation; and (4) a switching step. All four have well-understood physical origins, and all are expected in a ferroelectric. However, the two most obvious, remanence and hysteresis, are also produced by electrets and leaky dielectrics (Figure 2(d) and Section 2.3.1). They are therefore necessary but not sufficient to establish ferroelectricity.

Saturation is reached where the two branches of the loop merge: switching is complete, and any further increase in polarization with field is the ordinary dielectric response (Supplementary Note 4). In practice, saturation is often hard to reach. Different regions of a real material switch at different fields (Section 4.2), the fields needed can cause dielectric breakdown, and leakage currents can mask the saturated region. As a result, saturation is often not observed and is not, on its own, a reliable test.

This leaves the switching step (4) as the key trait. In an ideal ferroelectric, this originates from the unit cell dipoles having the same intrinsic switching field magnitude. As the field approaches $E_C$, the rate of reversal of unit cell dipoles is largest (usually manifested as domain growth/shrinkage) and the polarization rises steeply. Once reversal is complete, switching stops and the polarisation-field slope falls back to that of the intrinsic dielectric response. In this sense, the switching step is self-limiting. An electret or leaky dielectric has no such well-defined limit (there is no fixed set of unit-cell dipoles to reverse), and charge carriers can keep moving for as long as the field is applied. Practically this means the inferred polarization often appears to change most rapidly with field at the extremes of a P(E) loop. Confusingly, trying to switch a ferroelectric with a sub-coercive field would look similar, potentially leading to a false-negative diagnosis for ferroelectricity, which therefore emphasizes the need for additional supporting measurements. In both the electret and partially switched ferroelectric, the loop has no “knee” or “shoulder” features, only the smooth ellipse of Figure 2(d). The same distinction appears even more clearly in the switching current, $I(E)$, which measures the rate of change of polarization. A ferroelectric gives a current peak at $\pm E_C$, inside the field range, whereas an electret or leaky dielectric gives a current that is largest at the maximum field (Sections 3.3 and 5).

Two cautions apply. First, a non-linear lossy dielectric can produce a loop that, by eye, resembles a switching step.[1,63] The step should therefore be checked against the switching current and its frequency dependence (Sections 3.3 and 5), rather than judged from the loop shape alone. Second, $P(E)$ loops are macroscopic measurements. Direct evidence that the polarization originates from the crystal structure strengthens any claim of ferroelectricity. Examples are imaging domains, by optical or scanning probe microscopy, or mapping unit-cell polarization, by transmission electron microscopy.[11] These techniques have their own pitfalls, however, which are beyond the scope of this review.

## 3. How to measure a P(E) loop

So far we have considered where the shape of a $P(E)$ loop comes from. We now turn to how loops are measured in practice. There are two main approaches, and both measure the same quantity: the charge that flows through the electrodes as the polarization changes (Section 3.1).

The first approach collects this charge on a reference capacitor in series with the sample. In its simplest form, the Sawyer–Tower circuit, the voltage across this capacitor is proportional to the charge.[64] Sawyer and Tower introduced the circuit in 1930, about a decade after ferroelectricity was discovered in Rochelle salt, and it remains in use today.[1,9] The second approach measures the current as the field is applied, I(E), and integrates it numerically. Measuring the switching current goes back to Merz's pulse experiments of the 1950s.[65–67] Modern instruments built on this approach can also compensate for leakage currents.[68] Both approaches therefore yield a charge loop, Q(E), which is converted to P(E) by dividing by the electrode area. Strictly, this gives the component of polarization normal to the electrodes (Section 3.1).

In principle, the two approaches give the same loop. In practice, measuring the current is preferred. Integration smooths away detail, whereas the current shows directly *when* charge flows during the cycle, so switching peaks and leakage contributions can be told apart (Sections 3.3 and 3.5).

Polarization can also be measured as a function of temperature, by recording the current that develops as a poled sample is heated: a pyroelectric measurement. Repeating the measurement after poling in the opposite direction tests whether the polarization can be switched.[69] A brief introduction is given in Supplementary Note 3.

## 3.1 When we “measure polarization”, what do we measure?

A $P(E)$ measurement never measures polarization directly. What it records is the charge that flows through the external circuit when the polarization of a sample between two electrodes changes. This is because the bound charge at the sample surfaces changes too, and compensating (screening) charge must flow round the circuit onto the electrodes to balance it (Supplementary Note 2). The instrument measures this flow of charge (current), $I$. Three consequences follow:

- Only *changes* in polarization are measured, not its absolute value, so loops are conventionally assumed to be centered about $P = 0$.
- Only the component of polarization perpendicular to the electrodes contributes.
- Any other charge that flows is counted too.

For a perfectly insulating ferroelectric whose polarization reverses from $-P_{\mathrm{R}}$ to $+P_R$, $Q = 2P_{\mathrm{R}}A$, where $A$ is the electrode area.[63] For a sample that also conducts, the measured charge becomes $Q = 2P_{\mathrm{R}}A + \sigma EAt$, where $\sigma$ is the electrical conductivity, $E$ the applied field and $t$ the time for which it is applied.[63] Both contributions are discussed in more detail elsewhere.[4,63,70] The second term is the leaky-dielectric contribution of Section 2.3: it grows with field and time, and has nothing to do with polarization.

### *3.1.1 The atomic-scale origin of polarization*

To connect the measured charge to the atomic picture, consider again the imaginary material described in Supplementary Note 1. Inspired by $PbTiO_3$, it transforms from a cubic (paraelectric) to a tetragonal (ferroelectric) phase. In the cubic phase the cation sits at the centre of the cell, which is centrosymmetric and has no dipole moment (Figure 3(a)). Below the transition the cell elongates, and the cation has two equivalent off-centre sites, one on either side (Figure 3(b)). These two sites correspond to the two minima of the double-well potential in Figure 1(a). In either site, the centres of positive and negative charge are separated, giving a dipole moment. The dipole moment per unit volume is the polarization, and its value in a uniformly polarized region is the spontaneous polarization, $P_S$.

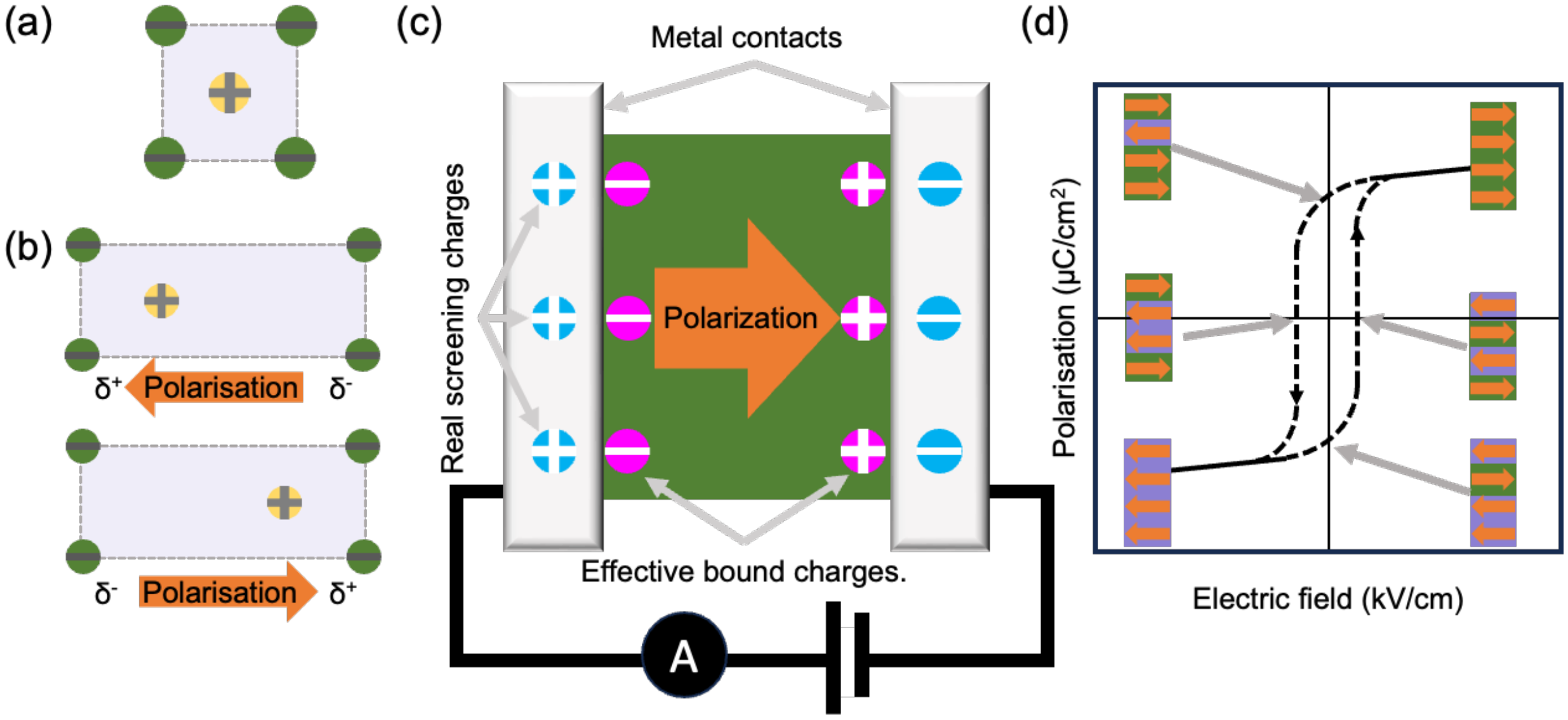

**Figure 3 | What we measure.** (a) Schematic 2D projection of the centrosymmetric cubic unit cell of the imaginary material (Supplementary Note 1). (b) Below the Curie temperature, the cell elongates and the cation moves to one of two energetically equivalent off-centre positions, giving oppositely oriented dipole moments. (c) On a larger scale, the polarization results in bound charges (pink circles) on the sample surfaces, such that screening charges of opposite sign (blue circles) accumulate in the electrodes to balance them. When an electric field switches the polarization, the bound charges reverse, and the screening charges flow from one electrode to the other through the external circuit. This current is what we measure (A); integrated over time, it gives the change in polarization (shown step by step in Figure S2). (d) Schematic of how

the polarization and domain structure evolve around a $P(E)$ loop; in the domain sketches, upward arrows denote positive polarization.

A real sample can contain spatial regions where a large number of unit cell polarizations are collectively aligned to form domains (Section 3.1.2). This has the consequence that the polarization usually plotted in a $P(E)$ loop is an effective response over all domains, which should be considered when interpreting extracted values of the remanent and saturation polarizations. The remanent polarization, for example, equals $P_S$ only if every region of the sample has been switched, there is no back-switching after field removal, and all polarization lies perpendicular to the electrodes. In most samples it is smaller.

### *3.1.2 Polarization states and ferroelectric domains*

Field-induced changes in domain microstructure are generally the most useful direct way to interpret genuine ferroelectric P(E) response. The imaginary material of Figure 3 is uniaxial, so it has only two domain states defined by opposing polarization orientations. In real materials, the number of possible states is determined by the symmetry elements lost at the phase transition; tetragonal $BaTiO_3$, for example, has six domain orientations (Section 2.1). Since the spontaneous polarization is uniform within each domain, the measured net polarization of the sample will be determined by the relative volume proportion of opposing domains (in the simple uniaxial case), and the corresponding screening charges in the electrodes (Figure 3(c)). The switching process usually involves the nucleation and growth of polar domains aligned with the field at the expense of others, as illustrated around the loop in Figure 3(d). At saturation, all domain polarisation is oriented the same way (i.e. monodomain) and at the coercive field, the two orientations are equal in volume and the net polarization is zero.

This simple picture hides the scope for complexity associated with real domain microstructures. Domains have characteristic sizes, can organize into hierarchical structures, and are separated by domain walls with properties of their own.[12,13,50,71–81] How domains nucleate and grow during switching, and how this is manifest in the hysteresis loop shape, is discussed in Section 4.

### *3.1.3 Screening charges*

Why do the electrodes matter? As described in Supplementary Note 1, the bound charges at the surfaces of a polarized sample create a depolarizing field that opposes the polarization. Mobile charge carriers accumulate or deplete at the metal electrodes to cancel (screen) these bound charges, as illustrated in Figure 3(c) and Figure S2. This screening diminishes the magnitude of the depolarizing field through the sample, allowing the polarization to remain stable. When an electric field changes the polarization, the bound charges change, and the screening charges must redistribute to follow them. That flow of charge through the external circuit is the switching current, the quantity actually measured in $P(E)$ and $I(E)$ loops (Section 3.1). Every reported $P(E)$ loop therefore rests on one assumption: that the screening charge faithfully follows the polarization. This is usually a good assumption, but it can fail in two ways. First, the charge must be able to flow fast enough. If the electrodes, contacts or leads have significant resistance, the screening charge response is limited and the loop is distorted, typically becoming more slanted (as opposed to square-like in appearance). A useful rule is that the circuit’s RC time constant (the series resistance times the sample capacitance) must be much shorter than the time over which switching occurs.[2] A simple test follows from this: in switching-current measurements, the switching kinetics (see Section 4) should not depend on electrode area.[2] Second, screening is never perfect at a real interface. A thin non-ferroelectric layer between electrode and sample, or a poorly conducting electrode, leaves a residual depolarizing field that can shift or distort the loop.

## 3.2 Sawyer–Tower: a charge-integration method

The Sawyer–Tower circuit is the classic way to measure ferroelectric loops, because it is simple to build (Figure 4(a)). A reference capacitor that is strictly linear is placed in series with the sample, so the same charge flows onto both. The voltage across the reference capacitor is therefore proportional to the charge, and hence to the polarization, while the voltage across the sample gives the field. For the field to be read correctly, the reference capacitor must be much larger than the sample’s capacitance, so that almost all the applied voltage falls across the sample.[1,2]

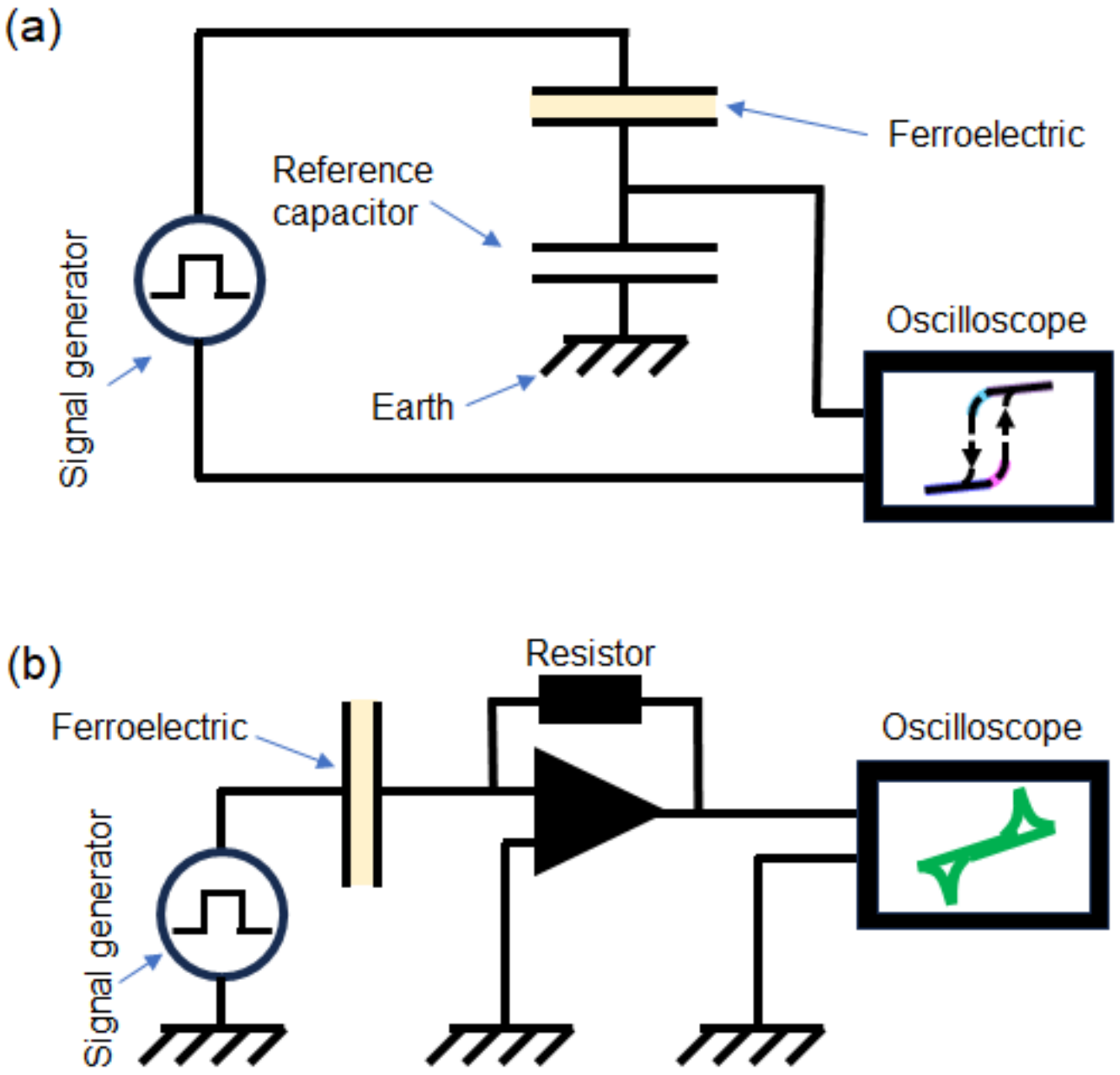

**Figure 4 | How to measure P(E) loops.** (a) Schematic representation of the Sawyer–Tower circuit: a reference capacitor in series with the sample collects the same charge, and its voltage, read on an oscilloscope, is proportional to the polarization. (b) Switching-current circuit: a transimpedance amplifier holds one side of the sample at (virtual) ground and converts the current flowing through it into a voltage.

Because the circuit simply adds up all the charge that flows, it cannot tell switching charge apart from conduction or electret contributions. A linear leakage current can be compensated by modifying the circuit, but a non-linear one cannot, and any conduction increases the ellipticity of the loop (Section 2.3).[1,2] The reference capacitor also introduces a problem of its own. When the applied voltage returns to zero, the charge stored on it leaves a voltage across the sample in the opposite direction, which can partially switch the polarization back; this is negligible only if the voltage left on the reference capacitor, about $P_{\mathrm{R}}A/C_{\mathrm{ref}}$, is well below the coercive voltage, which requires a reference capacitor far larger than the sample’s own capacitance. The reference capacitor must also have very low losses, ideally a loss tangent below 0.1% at the measurement frequency. This rules out electrolytic capacitors, despite their large capacitance; low-loss polymer-film capacitors meet the condition over a wide frequency range. For these reasons, separating ferroelectric from other contributions with a Sawyer–Tower circuit usually requires a pulse protocol such as PUND (Section 3.5).

## 3.3 Measuring polarization via switching currents

Measuring the current, rather than the integrated charge, shows directly *when* charge flows during the field cycle, which is why it is the preferred approach. A voltage, usually a triangular or sinusoidal wave, is applied to the sample. The current needed to keep its surfaces screened is then measured with a transimpedance amplifier (Figure 4(b)).[68] Because the sample is held at virtual ground, there is no reference capacitor and so no back-switching voltage.[2] Integrating the current gives the $P(E)$ loop, while the current itself also gives direct access to switching dynamics (Section 4).

The two signals carry the same information, seen differently. In a $P(E)$ loop, the evidence for ferroelectricity is the switching step (point 4 in Figure 1(d)). In an $I(E)$ loop, the same step appears as a current peak at $\pm E_C$, inside the field range. By contrast, the current from leakage is largest at the maximum field (Section 2.3.2). The waveform matters here. With a triangular wave the field changes at a constant rate, so the current is directly proportional to the slope $\mathrm{d}P/\mathrm{d}E$. With a sinusoidal wave the rate of change varies through the cycle, so the current peaks may be shifted slightly from the true coercive field.[2]

## 3.4 Measuring small ferroelectric signals

As interest moves to nanoscale devices, the total integrated charge associated with switching can become too small to measure directly and may approach the noise floor of commercial testers. An alternative is to measure the capacitance as a function of applied voltage, $\mathrm{C(V)}$. For a parallel-plate capacitor, the capacitance is proportional to the slope of the polarization-field response. A $\mathrm{C(V)}$ curve therefore peaks where the rate of polarization change with applied field is largest, near $\pm\mathrm{E_C}$, and integrating it gives the shape of the $\mathrm{P(E)}$ loop.[82] This approach has been used, for example, for confirming ferroelectric response in microscopic samples with volumes on the order of 10 $\propto\mu^3$.[45,59,83–87]

Integrated $C(V)$ loops are best treated as qualitative. Like $P(E)$ loops, hysteretic $C(V)$ curves can also arise from non-ferroelectric effects, such as charge trapping at interfaces or from voltage-dependent, non-ferroelectric components, such as those arising from Schottky barriers at the

ferroelectric–metal junctions. These are important for thin films and for semiconducting ferroelectrics.[37]

## 3.5 Pulse measurements: separating the ferroelectric contribution

Pulse measurements were first used to study switching dynamics and to estimate domain-wall mobility.[65,88] More recently, they have become the standard way to separate the ferroelectric contribution to a loop from everything else. The best-known protocol is Positive-Up-Negative-Down (PUND); a closely related approach using triangular waves is the double-wave method.[89–92] Switching dynamics are discussed in Section 4.

In PUND measurements, a sequence of voltage pulses is applied, as shown in Figure 5(a), usually after a pre-poling pulse that sets the sample in a known, “negative” state. The first positive pulse switches the polarization, so the measured current contains both the switching charge and every other contribution, such as the dielectric response and leakage. The second positive pulse (Up) finds the polarization already switched. It therefore measures only the non-switching contributions, which repeat identically every time a field is applied. Subtracting Up from Positive leaves the switching charge alone, and the negative pair (Negative and Down) does the same in the opposite direction. These contributions are shown schematically in Figure 5(b): ferroelectric switching appears in blue, and the non-switching contributions, including dielectric (Supplementary Note 4) and ionic contributions, in green. The switched polarization is $\Delta P = \frac{[(Positive-Up)-(Negative-Down)]}{2}$ which, for a well-behaved ferroelectric, is approximately $2P_R$.

The subtraction rests on two assumptions: (1) the ferroelectric part does not switch back between pulses; (2) the non-ferroelectric contributions are *identical* in the P and U pulses. Figure 5(c) illustrates the ideal case, in which displaced ions relax fully between pulses. The cartoon is schematic: in a real sample, mobile charges accumulate near the electrodes rather than within individual unit cells (Section 2.3.1). If the ions or trapped charges have *not* relaxed by the time the U pulse arrives, the two pulses differ and PUND can report a “switched” polarization that is not ferroelectric. Conversely, if part of the polarization switches back between pulses, the ferroelectric contribution is underestimated.[2] In addition, the non-switching contributions are also identical only if the voltage across the sample is the same in both pulses, which the switching current itself can prevent.[70] PUND is therefore a powerful test, but not an infallible one; varying the delay between pulses is a simple check.

The voltage pulse shape also matters. For extracting switching *kinetics*, the classic switching models were formulated for square pulses: the field is constant once applied, so any time dependence in the current comes purely from the switching process, which is the assumption behind most switching models.[67,93,94] The same subtraction can also be applied with triangular pulses at every voltage in the cycle, reconstructing a “switching-only” P(E) loop; this is available on commercial testers. Such loops can look beautiful even for leaky samples. Because they inherit PUND’s central assumption, however, they should be treated with care when used to extract physical quantities such as switching dynamics.[70]

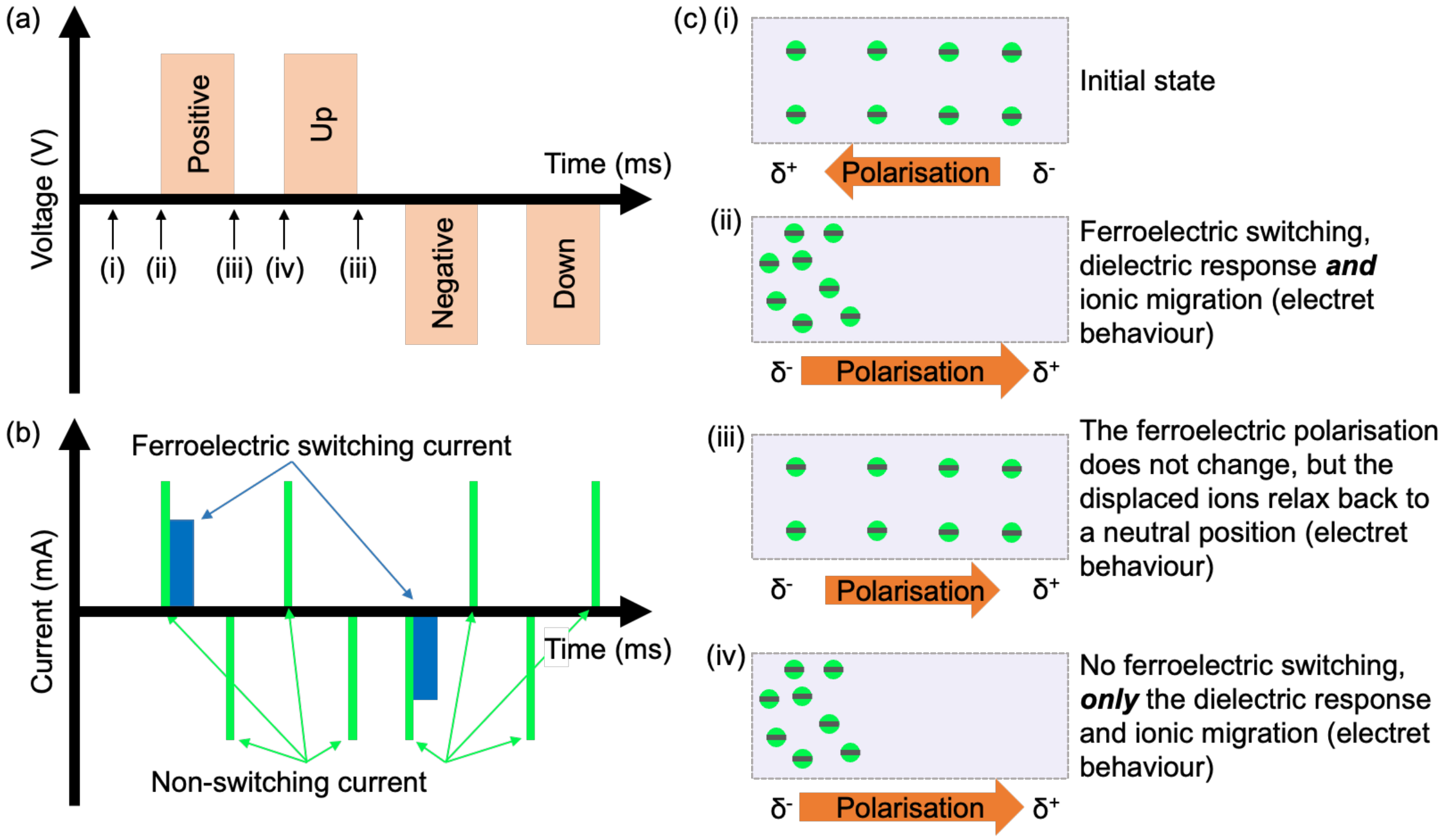

**Figure 5 | PUND measurements.** (a) Schematic of the applied voltage pulses, assuming the sample starts in a “negatively” poled state; many setups apply such a poling pulse first. (b) Schematic of the measured current for a ferroelectric, for the positive pulses in (a). Blue shows the ferroelectric switching contribution; green shows the dielectric and ionic contributions. (c) Cartoon of the origins of the measured current: (i) initial state; (ii) ferroelectric switching, dielectric response and ionic migration; (iii) once the field is removed, the ferroelectric polarization remains switched, but the displaced ions relax back and the dielectric contribution resets; (iv) no ferroelectric contribution, but the dielectric response and ionic migration remain. The subtraction assumes full relaxation in (iii) (see text). Note: for simplicity, the figure shows

only the dielectric and ionic contributions; in real samples, the measured current is $dD/dt$ plus the conduction current of any free charges, electronic or ionic.

## 4. Switching dynamics – kinetics and heterogeneous switching

Our simplified Landau–Ginzburg theory assumes that the whole sample switches at once, at a single critical field (Section 2.2). Real ferroelectrics do not, not even perfect single crystals. Switching everywhere at once would require every unit cell to cross the energy barrier simultaneously, which needs a far larger field than is ever applied in practice. Instead, switching from an initial monodomain state starts in a few small regions, usually at defects or at the electrodes, where reversed domains nucleate. Switching then proceeds through domain growth, facilitated by movement of the domain walls, which are interfaces between the transformed and untransformed regions.[1,2,95] This has two consequences for $P(E)$ loops.

**First, switching takes time.** Each nucleus needs time to form, and each wall needs time to move, and both happen faster at higher fields. Merz found that the switching time of $BaTiO_3$ crystals varies as $\exp(\alpha/E)$, falling steeply as the field increases.[1,65] There is therefore no sharp intrinsic threshold field: below the coercive field the sample can still switch at a slower rate, according to a thermally-activated process.[38] The coercive field measured in a P(E) loop therefore depends on how fast the field is swept. A faster sweep gives a wider loop, and a slower sweep a narrower one.[1] The coercive field is a property of the material *and* the measurement, not of the material alone.

**Second, switching is heterogeneous.** Different regions switch at different fields and times. This slopes the vertical sides of the loop and broadens the current peaks, as discussed in Section 4.2.

Because time-dependence matters, so does the shape of the applied field. Three waveforms are common:

- **Square pulses apply a constant field**, so any time dependence comes from switching alone. This is the case for which the classic switching models were formulated, which is why square pulses are preferred for studying switching kinetics.[67,93,94] These models have been extended to continuously varying fields,[96] but a systematic comparison of how the waveform affects the switching parameters extracted from measurements would be valuable.

- **Triangular waves** sweep the field at a constant rate, so the current is directly proportional to $\mathrm{d}P/\mathrm{d}E$ (Section 3.3).
- **Sinusoidal waves** are convenient for studying linear responses, such as dielectric and piezoelectric effects, through phase analysis.

The waveform changes the measured values: for instance, the frequency dependence of the coercive field is offset between sinusoidal and triangular waves.[97] Loops measured with different waveforms, amplitudes or frequencies are therefore, strictly speaking, not directly comparable.

## 4.1 Switching in single crystals

Even in a perfect single crystal, the polarization does not reverse everywhere at once. Switching proceeds in three stages, illustrated in Figure 6(a). First, reversed domains nucleate, usually at the electrodes. Next, they grow rapidly through the thickness of the sample along the polar axis. Finally, their walls move sideways until the reversed domains merge.[1] This sequence has been imaged directly in thin-film capacitors by piezoresponse force microscopy.[98]

Several models describe how the switched fraction grows with time:

- **Kolmogorov–Avrami–Ishibashi (KAI):** nuclei form and their walls then sweep freely through the sample, so switching is limited by domain growth.[94,96] This describes single crystals and epitaxial films well.
- **Nucleation-limited switching (NLS):** the sample behaves as many independent regions. Each switches quickly once a nucleus forms, but waits a different time for that to happen, so switching is limited by nucleation and can stretch over many decades of time.[2] This is more typical of polycrystalline films (Section 4.2).
- **Other statistical approaches** also exist.[99,100]

Whichever model is used, the fitted parameters are only meaningful if the voltage across the sample is constant, which is not guaranteed (Section 3.5).[70]

What does this mean for $P(E)$ loops? Because switching takes time and spreads through the sample, the polarization keeps changing as the field sweeps past $E_C$, rather than jumping at a single field. The vertical sides of the loop therefore slope (Figure 6(b)), and the switching peaks in the $I(E)$ loop broaden (Figure 6(c)). The faster the sweep compared with the switching time, the larger both effects (Section 4).

Uniaxial ferroelectrics tend to give the squarest loops, for example fully strained PZT films.[101] With only two polarization directions allowed, there are no 90° domains, and so none of the slower, strain-coupled switching they bring. At the other extreme, polycrystalline ceramics such as Nb-doped $Pb(Zr_{0.52}Ti_{0.48})O_3$ show gently sloping loop sides and broad current peaks, for reasons discussed in Section 4.2.[49,102]

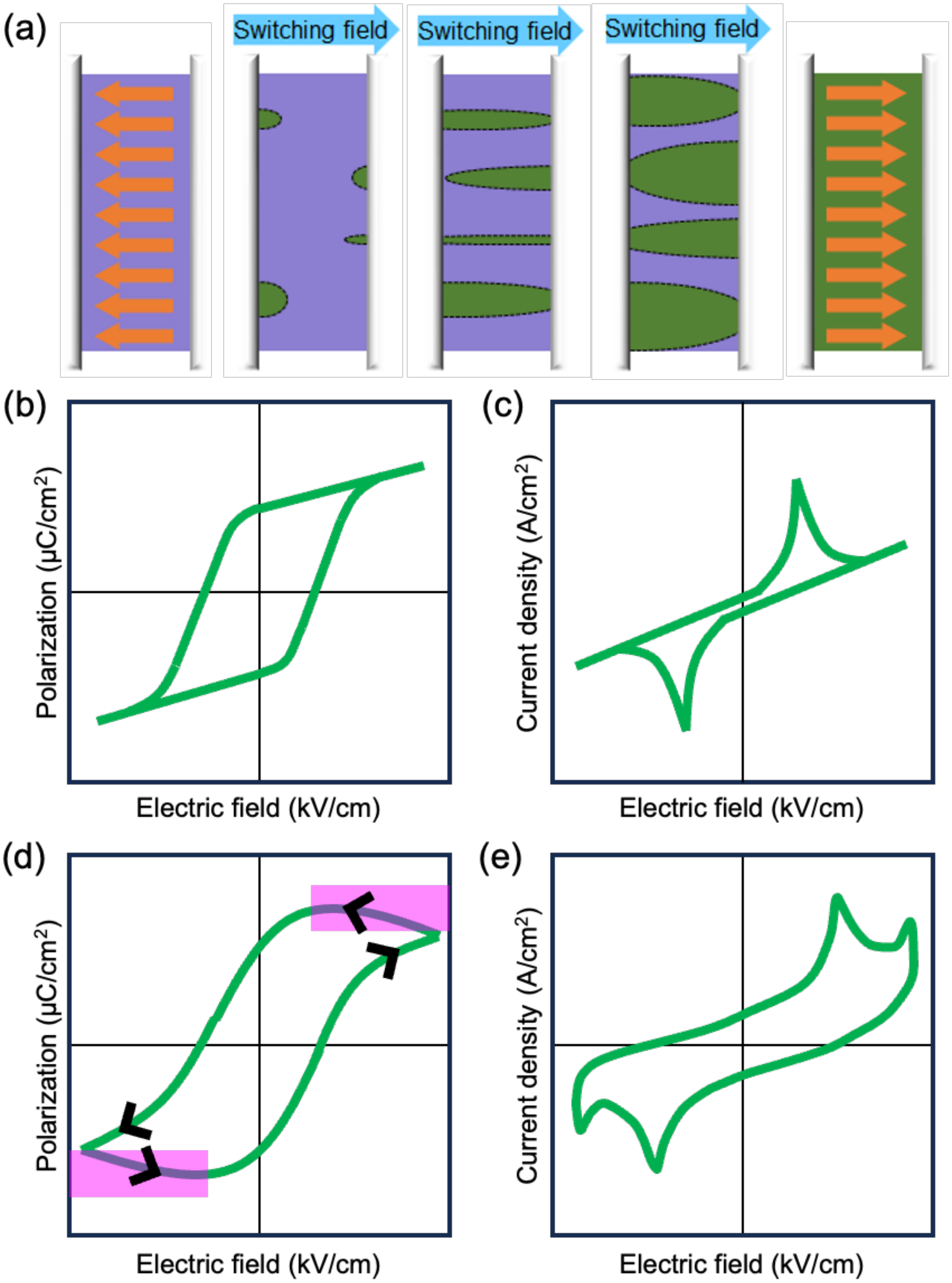

**Figure 6 | P(E) and I(E) loops including time dependence.** (a) Schematic of switching by nucleation and growth: reversed domains nucleate at the electrode, grow across the sample along the polar axis, and then widen sideways until the sample is fully reversed. Orange arrows show the polarization direction; green domains point right and purple domains point left, and black dashed lines mark domain walls. (b) $P(E)$ and (c) $I(E)$ loops for a material in which

switching takes time, with a linear dielectric contribution. Because switching continues as the field sweeps past $E_C$, the sides of the loop slope and the current peaks at $\pm E_C$ broaden. (d) $P(E)$ and (e) $I(E)$ loops with additional contributions from conduction and leakage (Section 4.3). The pink segment in (d) marks the polarization still increasing after the maximum field has been reached, a characteristic signature of leakage. In (e), ohmic conduction tilts the baseline, and non-ohmic conduction adds a secondary peak at the maximum field.

## 4.2 Switching in imperfect crystals

Real materials switch even less uniformly than perfect crystals, because different regions switch at different fields. A useful picture is to think of the sample as many small regions, each with its own square loop and its own coercive field; the measured loop is their sum.[103] If the local coercive fields are spread over a range, the sum has sloping sides and a broad current peak (Figure 6(b,c)), and the wider the spread, the more sloped the loop.

Three main factors spread the local coercive fields: [49,104–106]

- **Grain orientation.** In a polycrystal, each grain’s polar axis can lie at a different angle to the applied field, meaning a different resolved field component may apply to each. Furthermore, neighboring grains also mechanically constrain any switching that changes a grain’s shape.
- **Defects.** Dislocations, vacancies, grain boundaries and pores alter the local energy landscape. Some lower the barrier for nucleation, so their surroundings switch early. Others pin domain walls, slowing or stopping their motion and roughening the wall.[107–113]
- **Non-uniform fields.** Electrode geometry and interfaces can mean that the field distribution is not uniform and the field can differ locally from an assumed parallel plate capacitor field, even in high-quality single crystals.[83,84,87,114]

A consequence of this is that the coercive field read from a loop is the effective field that is needed over a specific material and geometry, not an intrinsic material constant. Building on the concept of Preisach[103], the more local factors affecting the coercive field, the larger the range of fields needed to switch a material. In contrast the narrower the distribution of coercive fields, as in high-quality single crystals and epitaxial films, the steeper the sides of a P(E) loop.

## 4.3 Non-linear, non-dielectric contributions – conductivity, leakage current and loss

Section 2.3 showed that conduction alone can produce a loop. Here we show how conduction distorts the loop of a real ferroelectric, and some approaches to recognize it. The measured current has three parts, and each depends on the field in a different way:

- the **switching current**, from polarization reversal, which peaks near $\pm E_C$;
- the **dielectric (displacement) current**, which charges the sample like a capacitor and is proportional to the *rate of change* of the field;
- the **conduction (leakage) current**, carried by electrons or mobile ions through the sample, which depends on the *field itself*.

The instrument integrates all three and reports the total as "polarization" after normalising by a user-specified electrode area.

These different field dependences produce a recognizable distortion. When the field reaches its largest applied positive value, $E_{max}$, at the tip of the loop, and starts to reverse, the dielectric current reverses sign in-step. The conduction current, however, is sustained in the same direction as long as the field stays positive. On the return branch (from $E=E_{max}$ to $E=0$), the measured "polarization" therefore keeps rising, so the highest point of the loop is reached *after* the field has reached its maximum and is being decreased (pink region in Figure 6(d)). A key distinction is between the conduction current and the conducted charge. The current follows the field and falls to zero at $E = 0$, but the charge is its running total. It therefore keeps growing for as long as the field is positive, and is largest at zero field on the return branch, after a full half-cycle of current in one direction. That is exactly where the remanent polarization is read, so leakage both rounds the loop and overstates the remanence. For a conduction current set only by the instantaneous field, the charge integrated in each half-cycle is inversely proportional to frequency (for ohmic conduction, it scales as $\sigma E_{max}/f$).[34,68] This distortion therefore grows as the frequency is reduced (Section 5). The dielectric and switching charges, by contrast, are to first approximation independent of frequency. In a leaky ferroelectric, the distortion is added to genuine switching, so a rounded loop neither proves nor rules out ferroelectricity.

The switching current helps separate these contributions (Figure 6(e)). Ohmic conduction, proportional to the field, tilts the baseline. Non-ohmic conduction rises steeply at high fields, so it appears as an extra peak at $E_{max}$, separate from the switching peaks at $\pm E_C$. PUND measurements can also remove conduction, with the caveats in Section 3.5.

# 5. P(E) loops in the real world

We now turn from concepts to measurements. This section compares real data from a well-behaved ferroelectric, a leaky ferroelectric, a leaky dielectric (a banana skin) and a simple electrical circuit (Figures 7 and 8). All four give hysteretic loops with an apparent remanent polarization, which shows why these two traits alone cannot diagnose ferroelectricity. Measurement details are given in the Supplementary Information.

## 5.1 P(E) loops of real ferroelectrics

Because our Landau–Ginzburg picture assumes only two opposing polarization states, our first example is a uniaxial ferroelectric: single-crystal triglycine sulfate, $(NH_2CH_2COOH)_3 \cdot H_2SO_4$ (TGS). TGS is a model uniaxial ferroelectric and can be grown in about two weeks. To make high-quality reference samples accessible, the recipe is given in Supplementary Note 5.

Switching currents measured on a large TGS crystal over three decades of frequency are shown in Figure 7(a), with the integrated $P(E)$ loops in Figure 7(b). At the lowest frequency, the current shows sharp switching peaks at about $\pm 1$ kV $cm^{-1}$ on an almost flat baseline. The loop shows all four traits of Section 2.3.2, with a remanent polarization of about 3 µC $cm^{-2}$: remanence, hysteresis, saturation and a clear switching step. Two trends with increasing frequency illustrate Section 4:

- **The baseline rises**, because the dielectric current is proportional to the sweep rate.
- **The loops slant and no longer saturate**, because the field reverses before switching is complete.

Throughout, however, the switching peaks shift only slightly to higher fields with increasing frequency, as expected from Section 4, but remain well inside the applied field range. A switching peak that persists at almost the same field over three decades of frequency is one of the strongest signatures of ferroelectricity. As Section 5.2 shows, artifact loops instead change markedly in size or shape with frequency.[115]

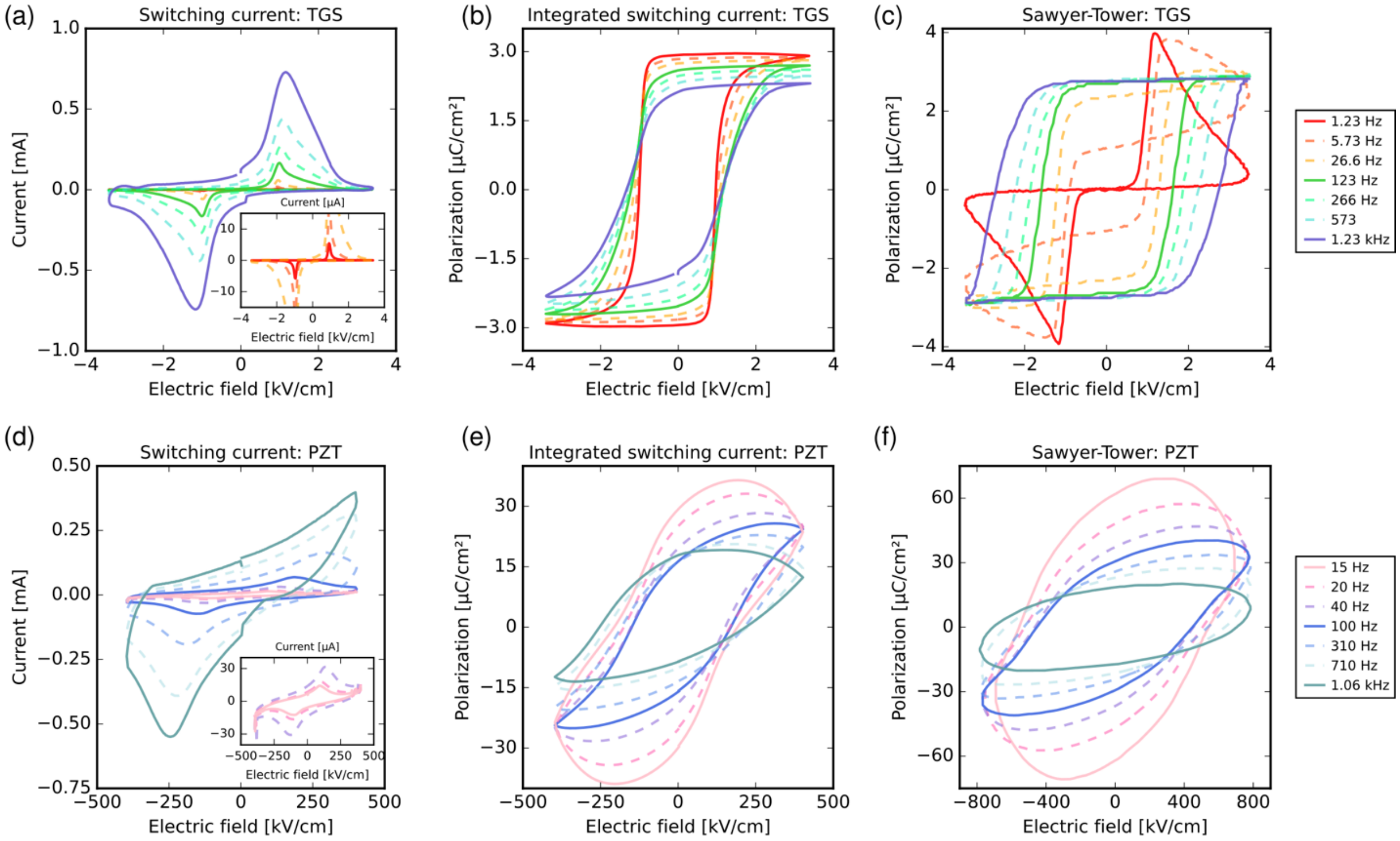

**Figure 7 | Measured P(E) and I(E) loops of real ferroelectrics.** (a) Switching currents of a TGS single crystal at frequencies from 1.23 Hz (red) to 1.23 kHz (purple). The inset shows the smaller switching currents at lower frequencies. (b) $P(E)$ loops integrated from (a). (c) The same crystal measured with a Sawyer–Tower circuit. (d) Switching currents of a leaky PZT thin film from 15 Hz (rose) to 1.06 kHz (green), on the same axis scale as (a). (e) $P(E)$ loops integrated from (d). (f) The same film measured with a Sawyer–Tower circuit, to a higher maximum field. For (d)–(f), lower frequencies were omitted because the loops were highly distorted.

The same crystal measured with a Sawyer–Tower circuit illustrates the pitfalls of Section 3.2 (Figure 7(c)). At 123 Hz and above, the loops look convincingly ferroelectric, but their apparent coercive field is larger than that from the current measurement and changes strongly with frequency, so it cannot be extracted reliably. At 1.23 Hz the loop collapses: the polarization spikes at the coercive field and then decays. A likely cause is the reference capacitor discharging through the oscilloscope’s input resistance during each cycle. Measuring the switching current avoids these problems and is, in most cases, much more robust. For an unknown material, we therefore recommend measuring over about three decades of frequency (e.g. 1 Hz to 1 kHz), which most systems can cover for bulk ceramics, single crystals and thin films.

The *I*(*E*) and *P*(*E*) loops of a typical leaky ferroelectric are shown in Figure 7(d)–(f). The sample is a $Pb(Zr_{0.4}Ti_{0.6})O_3$ thin film with poorly controlled stoichiometry, containing a non-ferroelectric pyrochlore phase (Supplementary Note 5). Leakage in such films is usually attributed to charged point defects, particularly oxygen and lead vacancies. Lead is volatile, so its loss is normally limited by adding excess lead to the precursor, and the electrical effect of vacancies can be reduced by donor doping, e.g. with Nb or La. Compared with TGS, the ferroelectric signatures are smeared out. In the current (Figure 7(d)), the switching contribution is hard to distinguish from a large background. In the integrated loops (Figure 7(e)), the polarization keeps rising after the maximum field, the leakage signature of Section 4. As a result, the loops round off, and the apparent remanent polarization exceeds the polarization at maximum field. Both effects grow as the frequency falls, because conduction charge accumulates with time (Section 3.1). Even so, at 100 Hz an S-shaped switching step is still visible near 150–200 kV $cm^{-1}$. The Sawyer–Tower loops, measured to a higher maximum field, are almost elliptical; on their own, they would provide little evidence of ferroelectricity (Figure 7(f)).

Finally, a note on extracting numbers. Polarization and coercive-field values depend directly on the electrode area and sample thickness, so both must be known accurately (Section 3.1). The electrodes must be in intimate contact with the sample and genuinely conducting (Section 3.1.3), and bulk samples must have parallel faces. Coercive fields depend on frequency (Section 4).[88] Values extracted from *P*(*E*) loops should therefore always be quoted with their measurement conditions.

## 5.2 P(E) loops of non-ferroelectrics

To show how non-ferroelectrics can produce convincing-looking loops, we follow Scott’s tongue-in-cheek approach and measure a banana skin in our ferroelectric tester.[34] We also measure a simple electrical circuit: a capacitor and resistor in parallel, between two back-to-back Schottky diodes, which simulate the equivalent circuit of a leaky ferroelectric with metal-ferroelectric Schottky junctions. The circuit case was analyzed in detail by Pintilie and Alexe.[37] Here we wish only to emphasize how general the problem is. Almost any sample can be modelled as a resistor and capacitor in parallel, and Schottky barriers at the electrodes are common. Many systems can therefore look “ferroelectric” under specific measurement conditions.

The banana skin behaves as a textbook leaky dielectric (Section 2.3). Its current (Figure 8(a)) is a mixture of an ohmic part, proportional to the field, and a capacitive part, which dominates at high frequency. There are no switching peaks at any frequency. At a casual glance, the integrated loop (Figure 8(b)) resembles that of a leaky ferroelectric, with hysteresis and an apparent remanent polarization. But it is a smooth rugby ball shape with no switching step, and the polarization keeps rising after the maximum field has been applied and is being reduced, the leakage signature of Section 4. Most tellingly, its size depends strongly on frequency. The apparent remanent polarization falls more than tenfold as the frequency rises from 60 Hz to 3 kHz. Compare this with TGS, where the switching peak stays at nearly the same field over three decades of frequency (Figure 7(a)).

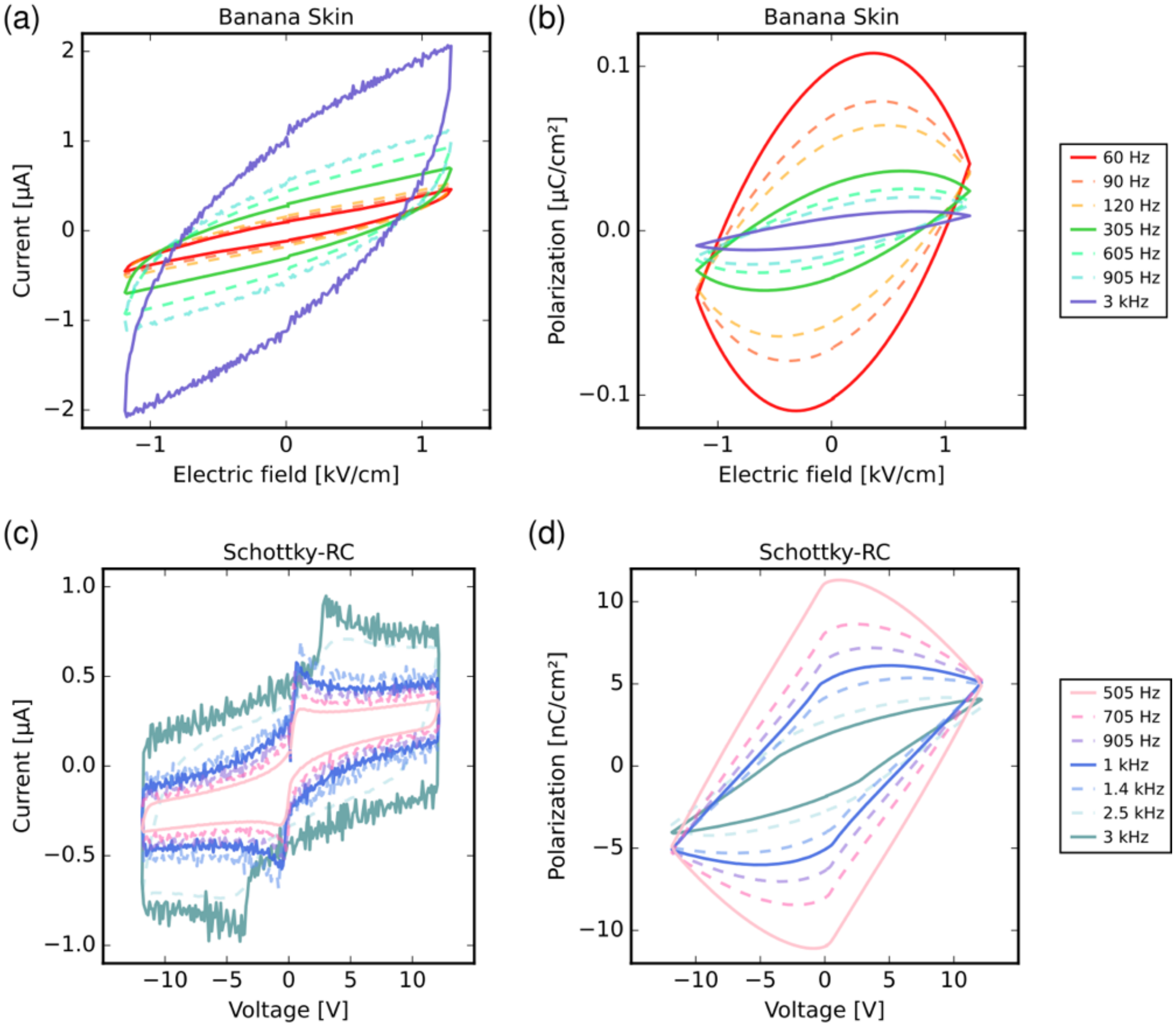

**Figure 8 | Measured P(E) and I(E) loops of non-ferroelectrics.** (a) Current vs. E-field of a slice of banana skin at frequencies from 60 Hz (red) to 3.005 kHz (purple), on the same axis scale as Figure 7(a). There are no switching peaks. (b) $P(E)$ loops integrated from (a), showing hysteresis and an apparent remanent polarization that falls strongly with increasing frequency. (c) Current of a 47 nF capacitor in parallel with a 100 MΩ resistor, between two back-to-back Schottky diodes, from 505 Hz (rose) to 3 kHz (green). The current shows steps near zero

voltage rather than switching peaks. (d) Charge loops integrated from (c), which change shape strongly with frequency.

The Schottky-RC circuit is more deceptive. At 1 kHz, its loop (Figure 8(d)) looks similar to a ferroelectric loop, complete with changes in gradient. Its current (Figure 8(c)), however, reveals the difference. Instead of peaks at $\pm E_C$, the current shows *step* features near zero voltage, where the diodes swap between conducting and blocking. The step feature means that a conduction path stays open whereas a ferroelectric switching peak rises and then falls once switching has completed. This is the self-limiting behavior of the switching (Section 2.3.2). The changes in gradient in Figure 8(d) are therefore not switching: they sit at zero voltage rather than at $\pm E_C$, and the shape of the loop changes markedly with frequency. These measurements show that hysteresis and an apparent remanent polarization can arise from several effects, none of which is ferroelectric, and highlight the value of first checking that the crystal structure is polar.[29]

## 5.3 Checklist for measuring P(E) loops

Below is a basic checklist for measuring the $P(E)$ loop of a suspected ferroelectric. Completing every item may not be possible for every system, but do not be surprised if a reviewer asks why something was not done.

(a) Is the material a candidate?

- Confirm that the structure is polar, belonging to one of the 10 polar point groups, typically by diffraction (Section 2.1). A centrosymmetric material cannot be ferroelectric.
- Check that the sample is homogeneous and free of second phases, for example by optical or electron microscopy.

(b) Preparing the sample and setup

- Test your setup on a known ferroelectric, such as TGS (Supplementary Note 5). Consider testing your setup on a simple resistor–capacitor circuit, to see what your system’s artifacts look like (Section 5.2).
- Measure the electrode area and sample thickness accurately. Errors in either translate directly into errors in polarization and field (Section 3.1).

- On bulk samples, aim for a parallel-plate electrode configuration by depositing electrodes on opposing faces. Interdigitated electrodes give non-uniform fields that are difficult to interpret.
- Ensure intimate contact between electrode and sample, with no air gaps or low-permittivity interfacial layers. Check that the electrodes are genuinely conducting (Section 3.1.3).

(c) Taking measurements

- Measure the switching current, not only the integrated loop (Section 3.3).
- Measure over about three decades of frequency (Section 5.1).
- Measure at several field amplitudes. A ferroelectric’s remanent polarization saturates once the field is well above $E_C$, whereas leakage contributions keep growing.
- If the loop is ambiguous, use a pulse protocol such as PUND or the double-wave method, and vary the delay between pulses (Section 3.5).
- For fast or high-current measurements, monitor the voltage across the sample directly, rather than assuming the programmed waveform (Section 3.5).

(d) Interpreting the data

- Look for self-limiting switching peaks at $\pm E_C$ in the current. The switching peaks should shift only slightly to higher fields with increasing frequency, but remain well inside the field range (Sections 2.3.2 and 5.1).
- Look for a **switching step** in the $P(E)$ loop, with a knee and a shoulder.
- Treat these as warning signs:
  - polarization still rising after the maximum applied field, and while the field strength is being reduced;
  - a loop whose size scales roughly as 1/frequency;
  - current *steps* rather than peaks;
  - switching that appears slower on larger electrodes (Sections 3.1.3, 4.3 and 5.2).

(e) Cross-checks

- Repeat with a different electrode material (e.g. silver versus gold) to change the contact barriers. Loops that change markedly point to interface effects.
- Measure as a function of temperature. Ferroelectric hysteresis should disappear above $T_C$.

- Direct visualisation of domain structure (e.g. by piezoresponse force microscopy) and ideally, field-induced changes in domain configuration, can provide complementary evidence to the hysteresis loops.

(f) <u>Reporting</u>

- Always report the waveform, frequency, field amplitude, temperature, electrode area and thickness, together with the raw current data (Section 4).

## 6. Conclusion

We hope new members of the ferroelectrics community will now see why $P(E)$ loops can provoke passionate debate about when they do, and do not, show ferroelectricity. A $P(E)$ loop is more than a measurement: it is an experimental picture of the double-well energy landscape. Each of its features has a physical origin, but not every loop that looks ferroelectric comes from that landscape.

When measuring $P(E)$ loops, look for all four traits that Landau–Ginzburg theory predicts for a ferroelectric (Figure 1). Hysteresis and remanence on their own are not reliable, because leaky dielectrics, electrets and even simple circuits produce them too. A switching step, however, often distinguishes ferroelectrics from electrets. The switching step is best confirmed in the switching current, as self-limiting peaks at $\pm E_C$ that stay at nearly the same field over a range of frequencies. Artifact loops, by contrast, change markedly in size or shape with frequency.

Finally, absence of evidence is not evidence of absence. A $P(E)$ loop that fails to show ferroelectricity does not prove the material is not ferroelectric, only that no ferroelectricity has been measured. The sample may simply be too leaky, or its coercive field beyond reach, in which case other approaches, such as pyroelectric measurements (Supplementary Note 3), may help.

## 7. Acknowledgement

The authors thank Freya Watson for useful discussions and feedback.

DME acknowledges funding from the Engineering and Physical Sciences Research Council (EP/T027207/1) and UK Research and Innovation (UKRI) through Quantum Technology Fellowship [UKRI1221]. RMQ acknowledges support from a UKRI Future Leaders Fellowship award (Grant Number UKRI1054). PFM acknowledges funding from the Chancellor’s Scholarship of the University of Warwick. JMG acknowledges financial support from the UK Engineering and Physical Sciences Research Council (EP/X027074/1) for the CAMIE Programme Grant.

AI was used for proofreading the manuscript, Claude Opus 5.5.

# 9. Supplementary information

## Supplementary Note 1: What are polar and pyroelectric materials?

Throughout this article we use an imaginary 2D material inspired by $PbTiO_3$, shown in Figure 3 and redrawn in Figure S1. In the high-temperature phase (Figure S1(a)), the cation (yellow) sits at the centre of a cell of anions (green): the cell is centrosymmetric, and the centres of positive and negative charge coincide. On cooling through the Curie temperature, $T_C$, the cation moves off-centre and the cell elongates (Figure S1(b)). The centres of charge separate, so each cell carries a dipole moment and inversion symmetry is lost. Such phase transitions are a rich subject in their own right.[3,42,44,116–118]

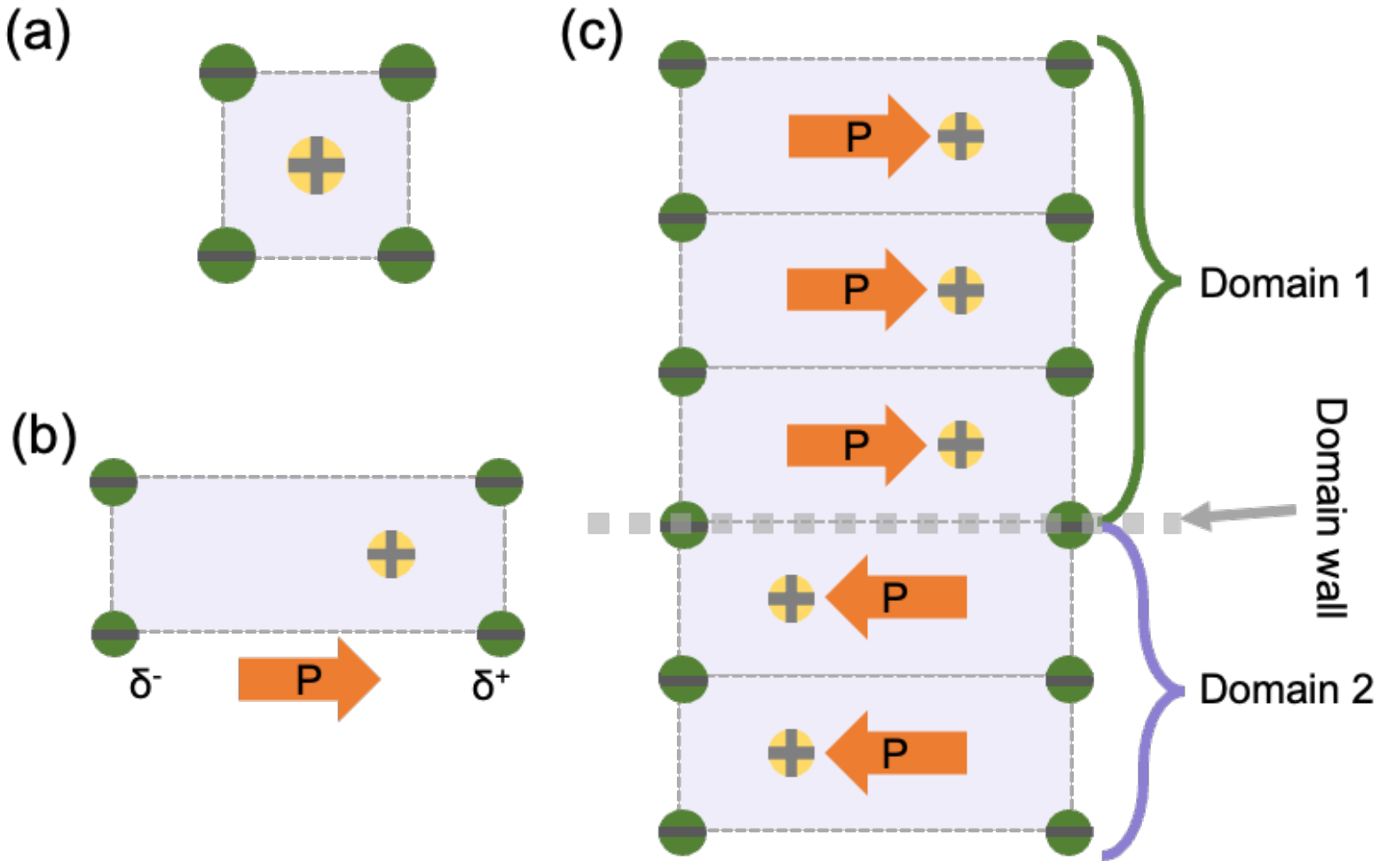

**Figure S1 | Polar order and correlations.** (a) Non-polar, centrosymmetric unit cell. (b) Polar unit cell: the cation has moved off-centre and the cell has elongated. (c) Polar cells forming two domains, which differ only in the direction of the cation displacement and are separated by a domain wall (dashed line).

The unit-cell dipole moments illustrated in Figure S1(b) are the origin of the macroscopic polarization, which is the property that makes ferroelectrics and pyroelectrics interesting. The polarization is the dipole moment per unit volume, averaged over many unit cells.[119] Landau–Ginzburg theory treats this continuous vector field, **P**, as the order parameter (Section 2.2). A consequence of real finite-sized samples is the possibility for uncompensated bound charges at the surfaces, with bound charge surface densities equal in magnitude to the normal component of **P** at the surface. These bound charges create a depolarizing field that opposes **P**. Free charge that screens the surfaces can largely remove this field (Section 3.1.3) due to e.g. adsorbates on free exposed surfaces or mobile charges in electrodes.

The off-centre cation makes the system polar, but this is not by itself enough for the material to be ferroelectric. If a material is polar but its polarization cannot be switched, it is only pyroelectric. In all polar materials, ferroelectrics included, a temperature change alters the dipole moment of each cell, and hence the bound surface charge. The screening charges then flow through the circuit, just as in Figure S2(b), but driven by temperature changes, and this pyroelectric current is what the measurements of Supplementary Note 3 detect.[1,5]

If the material is polar and the direction of its spontaneous polarization can be switched by an electric field, then it is ferroelectric: this would allow the switching of Domain 2 in Figure S1(c) into Domain 1, and vice versa. In a non-ferroelectric pyroelectric, such as tourmaline, an electric field cannot do this; in fact single-crystal tourmaline does not even have these domains. Evidence of switching is therefore needed before a material can be called ferroelectric. We note that, because the symmetry requirements of ferroelectrics and pyroelectrics are the same, resonant (anomalous) X-ray scattering, which breaks Friedel’s law, can determine the direction of the polarization but cannot tell whether the material is ferroelectric or only pyroelectric.[120]

## Supplementary Note 2: Bound and screening charges

Once electrodes are placed on the polar surface of a ferroelectric, the polarization can be screened. Figure S2(a) scales up the two domains of Figure S1(c) to a macroscopic sample with electrodes. The effective *bound charges* (pink) are not separate particles: they are the net charge left where the polarization terminates at the surface. In contrast, the *screening charges* (blue) are free charges in the metal, which gather opposite the bound charges of the ferroelectric and largely cancel the depolarizing field. In the two-domain cartoon sample drawn here, both change sign from one domain to the other (domains are discussed in Section 3.1.2).

When a field favouring polarization to the right is applied, it switches the lower domain (Figure S2(b)). Its bound charges reverse, and the screening charges opposite them now have the wrong sign. They are forced to re-distribute, and the only route from one electrode to the other is the external circuit: this current flow is what the ammeter, A, measures. Once every bound charge is screened again (Figure S2(c)), the switching current stops. In a perfect material, no charge crosses the ferroelectric itself: inside it, the circuit is closed by the tiny shift of the ions as the polarization reverses. Integrating the current over time and dividing by the electrode area gives the change in polarization; a domain that reverses completely contributes $2P_S$ per unit area. This is why a $P(E)$ loop records only changes in polarization (Section 3.1). The applied voltage also charges the electrodes, as in any capacitor, and this dielectric charge flows too (Supplementary Note 4). Together, these make up the displacement current, $\mathrm{d}D/\mathrm{d}t$; any free charge that leaks through the sample, electronic or ionic, adds a conduction current (Section 4.3).

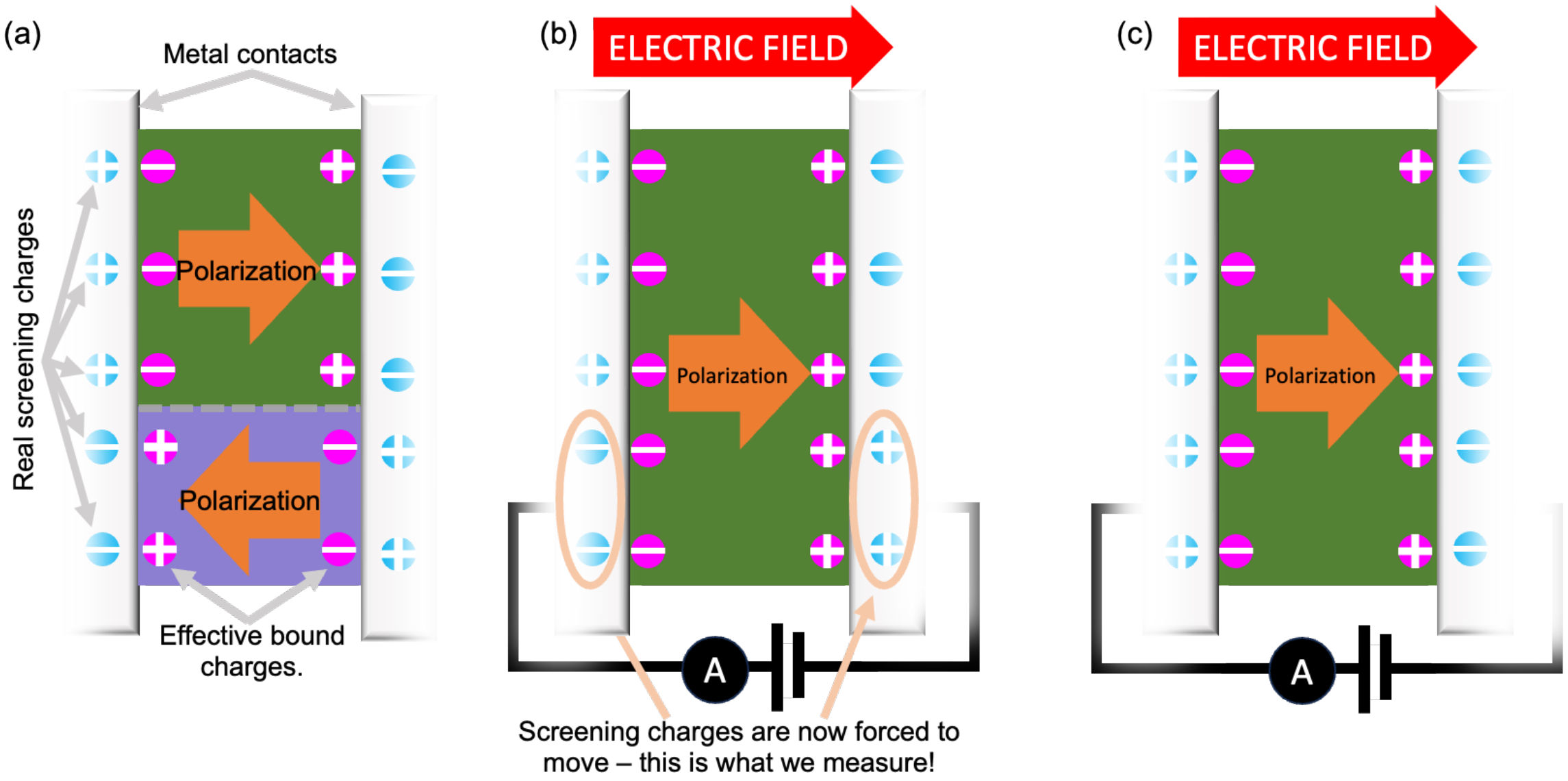

**Figure S2 | Bound charges, screening charges and the switching current.** A ferroelectric between two metal electrodes. (a) Two domains of opposite polarization. Bound charges (pink) sit at the surfaces where the polarization ends; screening charges (blue) in the metal gather opposite them. (b) A field has switched the lower domain. Its bound charges have reversed, so the screening charges opposite them (circled) now have the wrong sign and must flow round the external circuit; this current is what the ammeter (A) measures. (c) Every bound charge is screened again, and the switching current stops. For clarity, (b) shows the bound charges reversing before the screening charges move; in reality, they change together as the domain switches. The ordinary capacitor charge set by the applied voltage is not shown.

## Supplementary Note 3: Pyroelectric measurements

**Why use them?** Some materials have such large coercive fields, or are so leaky, that a $P(E)$ loop cannot be measured before breakdown (Section 2.3.2). A pyroelectric measurement avoids reversing an existing polarization: it sets the polarization direction at $T_C$, where the polarization is just forming and a small field is enough.[1]

**How does it work?** The measurement has three steps:

1. **Pole:** cool the sample through $T_C$ with a field applied, so that most of the sample adopts the polar state favoured by the field.
2. **Short-circuit:** at low temperature, remove the field and connect the two electrodes.
3. **Measure:** heat back through $T_C$ while recording the current. As the polarization falls to zero, the screening charges that balanced it flow back through the circuit; integrating this current gives $P(T)$.

Full details and measurement circuits are given by Lines and Glass.[1]

**What does it show?** If the experiment is repeated after cooling in the opposite field, the current should reverse sign, showing that an electric field can set the polar direction; this is the evidence used for materials such as $FeCr_2S_4$.[69] It is weaker evidence than switching within the ferroelectric phase, because the field acts only while the polarization is forming.

**What can go wrong?** Field cooling can also trap charge, for example near the electrodes, which is released on heating as a thermally stimulated current. Because this current also reverses with the poling field, it can mimic a pyroelectric signal: the electret problem of Section 2.3 in another form. Two checks separate them:

- Changing the heating rate changes the size of a pyroelectric current but not the temperature of its peak. A trapped-charge peak shifts to a different temperature.
- Within the ferroelectric phase, a pyroelectric current reverses sign when the sample is cooled instead of heated. Trapped charge, once released, gives no current on cooling.

**A special case.** In materials that are already ferroelastic before they become ferroelectric, such as tetragonal tungsten bronzes, the two field directions need not give equal currents. The polarization forms within an existing ferroelastic domain structure, so the field cannot make the sample single-domain.[121–124]

## Supplementary Note 4: What contributes to P(E) loops?

A $P(E)$ loop records every change in polarization that the field produces, not only switching. Here we look at the three ways a material can respond to a field (Figure S3), and at how these responses add up in a loop.

**How can a material respond to a field?** In any insulator, the field drives positive and negative charges in opposite directions. In the ionic crystal of Figure S3(a), cations and anions move apart, giving each cell a small dipole that disappears when the field is removed. At low fields, this induced polarization is linear in the field,

$$P = \varepsilon_0 \chi_e E \qquad \text{Eq. (S1)}$$

where $\varepsilon_0$ is the permittivity of free space, $\chi_e = \varepsilon_r - 1$ is the dielectric susceptibility and $\varepsilon_r$ the relative permittivity, which is in general anisotropic.[119] At high fields the response can become non-linear, but it remains reversible.

A polar material (Figure S3(b)) has a dipole in every cell even at zero field. The field lengthens or shortens this dipole, and changes the shape of the cell, but cannot reverse it, so this response is also reversible. A ferroelectric (Figure S3(c)) responds in both ways, and in one more: a large enough field moves the cation to the equivalent site having opposite dipole moment direction, where it stays when the field is removed. Only switching leaves a change in polarization that persists at zero field.

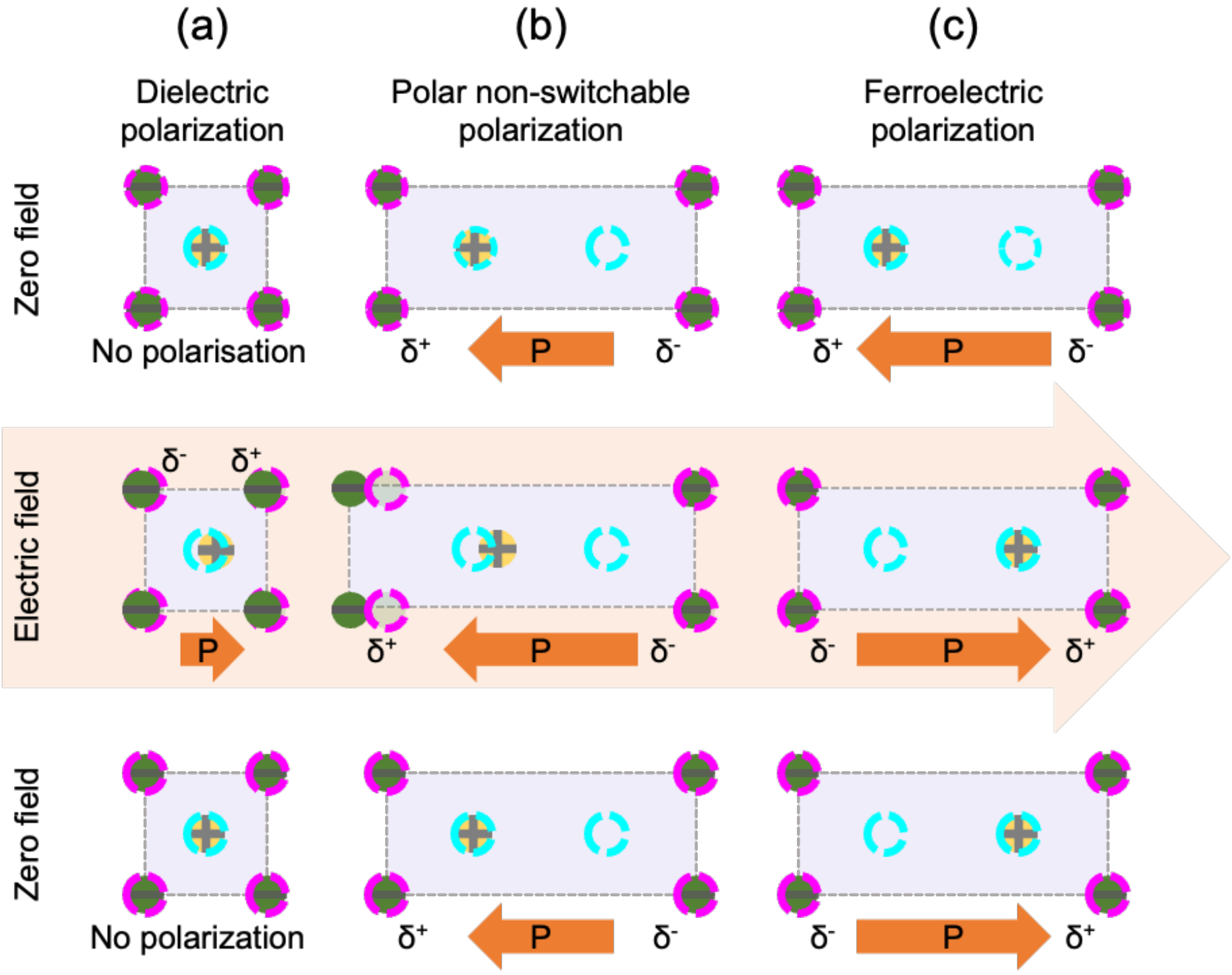

**Figure S3 | How different materials respond to an electric field.** Unit cells at zero field (top), in an applied field (middle) and after the field is removed (bottom). (a) Non-polar dielectric: the field displaces the cation and anions in opposite directions, inducing a dipole that disappears with the field. (b) Polar, non-switchable material: the field changes the existing dipole and the shape of the cell, reversibly. (c) Ferroelectric: the field moves the cation to the other equivalent site, where it stays. Green: anions; yellow: cations; dashed circles: equilibrium positions (pink) and possible sites (blue).

**What does a loop detect?** A $P(E)$ measurement records only changes in polarization (Section 3.1 and Figure S2). The spontaneous polarization of a polar material that cannot be switched is therefore invisible: like a dielectric, it gives a single line through the origin. Only switching reveals the spontaneous polarization, because reversing it changes the polarization by $2P_S$.

**How do the responses add up?** Intrinsic switching alone gives the idealised square loop: the polarization jumps from $-P_S$ to $+P_S$ at the coercive field, $E_C$, and the branches are flat. The $I(E)$ loop is zero except for a sharp peak at each coercive field, where the switching charge flows. High-quality single crystals measured well below $T_C$ come close to this shape.[2]

Every ferroelectric is also a dielectric, so the reversible responses of Figure S3 add to switching.[1] They tilt the saturated branches and, with a triangular waveform (Section 3.3), add a constant current, positive while the field rises and negative while it falls, which lifts the $I(E)$ baseline into a rectangle; both effects can be seen in Figure 6(b,c). The slope of a saturated branch, $\mathrm{d}P/\mathrm{d}E = (\mathrm{d}^2\Delta G/\mathrm{d}P^2)^{-1}$ from Eq. (3), is the inverse curvature of the occupied free-energy well in Figure 1(a), so the branches steepen as the well flattens on approaching $T_C$.[1]

**What about strain?** Electric fields also deform the cells. In every material, a field produces a small strain proportional to $P^2$, whichever way the field points, and the effect is called *electrostriction*. In a polar material, the cell is already distorted, and the strain changes linearly with the field and reverses sign with it, leading to *piezoelectricity*. This can be viewed as electrostriction biased by the spontaneous polarization,

$$d = 2\varepsilon_0\varepsilon_r Q P_S \qquad \text{Eq. (S2)}$$

where $d$ is the piezoelectric coefficient and $Q$ the electrostrictive coefficient, which are third- and fourth-rank tensors, respectively.[49] Because $d$ is linearly proportional to $P_S$, oppositely polarized domains respond in opposite directions. Ferroelectrics must therefore be poled before use as piezoelectrics,[102,125] and switching gives their strain–field loops a characteristic “butterfly” shape. For a mechanically free sample, the piezoelectric response is already part of the measured permittivity, so it adds no separate term to the $P(E)$ loop.

**What is left out?** The picture above ignores time dependences. Slower mechanisms, such as space-charge and interfacial polarization, and leakage currents are lossy and frequency dependent: they can open or round a loop without any switching (Section 4.3).

## Supplementary Note 5: Sample preparation and measurement details

TGS was prepared by reacting equimolar parts of sulfuric acid and glycine (both 99.99%, Sigma-Aldrich) in filtered deionized water. The reacted TGS was crystallized by slow evaporation at 30 °C. The best crystals were harvested and dissolved in filtered deionized water at 40 °C to a concentration of 40 g per 100 ml of $H_2O$. The final TGS crystals were grown by slow evaporation at 30 °C. After about 4 days, the temperature was lowered by about 0.5 °C per day until it reached 25 °C. The growth process yields TGS crystals 10–20 mm long and 5–6 mm wide.

### Experimental methods for measurements of Figures 7 and 8:

- An aixACCT TF Analyzer 3000 in combination with a Trek 2000 voltage amplifier from Advanced Energy was used to acquire the switching current and polarization. Number of averages: 3.
- For the Sawyer–Tower circuit we used a reference capacitor of 470 nF for both samples. The signal was generated using a SONY Tektronix AFG310 function generator in combination with the voltage amplifier WMA-02 from Falco Systems. The signal was acquired using a Tektronix TDS 2024C digital oscilloscope.

Preparation of samples used in measurements of Figures 7 and 8:

- PZT sample: The lead zirconate titanate film, $Pb(Zr_{0.4}Ti_{0.6})O_3$, was grown using metal-organic decomposition. A precursor solution was prepared by dissolving Pb-ethylhexanoate, Ti-isopropoxide, and Zr-n-propoxide (Alfa Aesar GmbH, Karlsruhe, Germany) in stoichiometric amount in ethyl-hexanoic acid and xylene. The solution was then spin coated on standard Pt-coated silicon substrate, followed by a drying period of 5 min in air at 70 °C. Then the film was pyrolyzed in air at 300 °C and subsequently crystallized by conventional thermal annealing in air at 650 °C. The process was repeated five times to yield the desired thickness of 500 nm. The film consists of a ferroelectric phase surrounded by a pyrochlore phase.

- TGS: The as-grown crystals (see above) were cleaved perpendicular to the polar *b*-axis to give plates 0.5–1 mm thick. About 20 nm thick gold electrodes were deposited by RF sputtering on the cleaved surfaces to obtain plane-parallel capacitors for electrical characterization.
- Banana skin: Slices of banana skin with 0.1 mm thickness were dried for one hour on a hotplate in air at 80 °C. Silver paste contacts served as electrodes.
- Schottky-RC: A 100 MΩ resistor was connected in parallel with a 47 nF ceramic capacitor and terminated by two back-to-back Schottky diodes of type BAT86, one on each side.